\documentclass[11pt]{article}
\usepackage[utf8]{inputenc}
\usepackage[T1]{fontenc}
\usepackage[margin=1in]{geometry}
\usepackage{amsmath,amsfonts,amssymb,mathtools,bm}
\usepackage{booktabs,array,enumitem,xcolor,needspace}
\usepackage{authblk}

\usepackage{setspace}
\usepackage[hang,flushmargin]{footmisc}

\usepackage[numbers,sort&compress]{natbib}
\usepackage{hyperref}
\usepackage[normalem]{ulem}

\makeatletter
\newcommand\freefootnote[1]{%
  \begingroup
  \let\thefootnote\relax
  \def\Hy@footnote@currentHref{author.email}%
  \footnotetext{#1}%
  \endgroup}
\makeatother
\newcommand{\GM}{\mathrm{GM}}

\newcommand{\Tr}{\operatorname{Tr}}
\newcommand{\Rea}{\operatorname{Re}}

\newcommand{\Z}{\mathbb Z}

\newcommand{\zhat}{\widehat Z}
\newcommand{\bk}{\bm k}
\newcommand{\br}{\bm r}
\newcommand{\q}{\mathtt q}
\title{\bfseries Collapse of Genuine Multi-Entropy in Gaussian States}
\author[$\dagger$,$\ddagger$]{Hugo A.~Camargo}
\author[$\spadesuit$,$\heartsuit$,$\dagger$]{Norihiro Iizuka}
\author[$\blacklozenge$]{Mitsuhiro Nishida}
\affil[$\dagger$]{\it National Center for Theoretical Sciences, National Taiwan University, Taipei 106319, Taiwan}
\affil[$\ddagger$]{\it Department of Physics, National Sun Yat-sen University, Kaohsiung 80424, Taiwan}
\affil[$\spadesuit$]{\it Department of Physics, National Tsing Hua University, Hsinchu 300044, Taiwan}
\affil[$\heartsuit$]{\it Yukawa Institute for Theoretical Physics, Kyoto University, Kyoto 606-8502, Japan}
\affil[$\blacklozenge$]{\it National Institute of Technology, Yuge College, Ehime 794-2593, Japan}
\date{}

\begin{document}
\maketitle
\thispagestyle{empty}
\setcounter{page}{0}
\vspace{-.3in}
\begin{abstract}
We prove that for finite-mode pure bosonic Gaussian states and integer replica index $2 \le n < \q$, the $\q$-partite R\'enyi genuine multi-entropy (GM) collapses to a state-independent linear combination of multi-entropies involving at most $\min(n,\q-2)$ parties. The proof uses a Fourier-space determinant formula valid for arbitrary integer $\q,n\ge2$, without assuming any permutation symmetry. At $n=2$, factorization into bipartition purities implies that $\GM_2^{(\q)}=0$ for all odd $\q$ and $\GM_2^{(\q)}\propto I_{\q-1,2}$ for even $\q$, where $I_{\q-1,2}$ is the R\'enyi-2 $(\q-1)$-partite information. In particular, for arbitrary finite-mode pure bosonic Gaussian states with $n< \q$, we obtain $\GM_n^{(4)}(a)=\left(\frac{n^2-3n+3}{3n^2}-a\right)I_{3,n}$, for $\q = 4$, and $\GM_n^{(5)}(b) =\left(b+\frac{n-1}{2n^2}\right) \partial_b\GM_n^{(5)} $ for $\q=5$. Here $\partial_b\GM_n^{(5)}$ is a $b$-independent linear combination of two- and three-party multi-entropies. Thus the low-index collapse conjectured in \cite{Akella:2026rbe} 
for stabilizer states holds for the Gaussian class. We also give Gaussian examples where collapse fails at $n\ge\q$, and examples of $\GM_2^{(3)}\neq0$ and $\GM_2^{(4)}(a=1/12)\neq0$  due to a non-Gaussian perturbation. Conversely, a nonzero $\GM_2^{(3)}$ or $\GM_2^{(4)}(a=1/12)$ excludes local-unitary equivalence to a pure bosonic Gaussian state. We also discuss $\GM_2^{(3)}$ as a witness of nonlocal magic in qubit systems.
\freefootnote{
E-mail: \href{mailto:hugo.camargo@phys.ncts.ntu.edu.tw}{\texttt{hugo.camargo@phys.ncts.ntu.edu.tw}},
\href{mailto:iizuka@phys.nthu.edu.tw}{\texttt{iizuka@phys.nthu.edu.tw}},
\href{mailto:mnishida124@gmail.com}{\texttt{mnishida124@gmail.com}}}
\end{abstract}
\setcounter{footnote}{0}
\newpage

\tableofcontents

\section{Introduction and summary}

Genuine multi-entropy (GM)~\cite{Iizuka:2025ioc,Iizuka:2025caq} is designed to detect genuine $\q$-partite entanglement. It is constructed from replica multi-entropies~\cite{Gadde:2022cqi,Penington:2022dhr} by cancelling contributions involving fewer parties, so that a nonzero value signals genuine $\q$-partite entanglement. 
Multi-entropy is a natural multipartite generalization of R\'enyi entanglement entropy. For $\q$ parties and integer R\'enyi index $n\ge2$, it is defined through a contraction of $n^{\q-1}$ replicas.\footnote{The $n\to1$ limit is of particular interest in holography and requires analytic continuation in $n$.} This raises a basic question: while GM is designed to detect genuine $\q$-partite entanglement, what information about that entanglement does its value actually encode for given $\q$ and $n$?

For stabilizer states, explicit examples suggest that GM at low replica index can be expressed entirely in terms of multi-entropies involving fewer parties. We refer to this reduction as `collapse'.  For random qubit
graph states, the four-party collapse $\left. \GM_{n=2}^{(\mathtt q = 4)}\right|_{a=1/3}=-I_{3,n= 2}/4$ was first observed
 by Ref.~\cite{Iizuka:2025pqq}, where $I_{3,n=2}$ is the R\'enyi-2 tripartite information. Through the analysis of the toric code, the four-party GM obeys
analogous relations at $n=2$ and $n=3$, and in Ref.~\cite{Akella:2026rbe}, it is 
conjectured that, for stabilizer states with $\q\ge4$ and $n<\q$, the $\q$-partite GM
reduces to a linear combination of multi-entropies involving at most $\q-2$ parties. 

While the above observations concern stabilizer states, a related simplification occurs for Gaussian states as well. At $n=2$, the three-party replica partition function factorizes into bipartition purities, yielding a vanishing three-party GM, $\GM^{(3)}_{n=2} = 0$~\cite{Harper:2025uui, Camargo:2026xrd}. In this paper we extend previous work and establish low-index collapse for \emph{arbitrary} finite-mode pure bosonic Gaussian states. The starting point is a Fourier-space formula that writes the multi-entropy at arbitrary $\q$ and integer $n$ as a sum of logarithmic determinants over the characters of the replica group. The state need not be symmetric under permutations of parties, and its kernel may be complex. The formula makes one feature manifest: merging two parties that carry the same replica phase leaves the determinant of that Fourier sector unchanged.  Since each Fourier sector contains at most $n$ distinct phases, the
$\q$-partite multi-entropy can be expressed in terms of multi-entropies involving at most $n$ parties. At $n=\q-1$, each sector with $\q-1$ distinct phases cancels against the unique term in GM that merges the two parties sharing a phase. Thus, for $2\le n<\q$, GM reduces to a state-independent linear combination of multi-entropies involving at most $\min(n,\q-2)$ parties.

At $n=2$, we obtain a complete answer for arbitrary $\q$ in the Gaussian class. The replica partition function factorizes into a product of purities over all distinct bipartitions. Consequently, GM vanishes for odd $\q$ and is proportional to the $(\q-1)$-partite R\'enyi-2 information for even $\q$, with a state-independent coefficient.

For four and five parties, we obtain explicit formulas covering all integers $2\le n<\q$:
\begin{align}
\GM_n^{(4)}(a)&=\left(\frac{n^2-3n+3}{3n^2}-a\right)I_{3,n}, \qquad n=2,3,\label{eq:collapseGaussianq4}\\
\GM_n^{(5)}(b)&=\left(b+\frac{n-1}{2n^2}\right)\partial_b\GM_n^{(5)}, \qquad n=2,3,4.\label{eq:collapseGaussianq5}
\end{align}
Here $a$ and $b$ parametrize the four- and five-party GM families, respectively, and $\partial_b\GM_n^{(5)}$ is a $b$-independent linear combination of two- and three-party multi-entropies. These formulas express the four-party GM entirely in terms of bipartition entropies and the five-party GM in terms of two- and three-party multi-entropies.
For $n\ge\q$, collapse no longer holds in general, as we demonstrate with an exact Gaussian example at $\q=n=3$ and numerical tests at $\q=4$.

What can we learn from the collapse identities at $n < \q$? Since the collapse identities hold for every finite-mode pure bosonic Gaussian state and multi-entropies are invariant under unitaries acting within each party, a violation of these collapse identities at $n < \q$ certifies that the state is not local-unitarily equivalent to any pure bosonic Gaussian state. 
The simplest case is $\GM_2^{(3)}$, which vanishes
for every finite-mode pure bosonic Gaussian state. In
Sec.~\ref{sec:NonGaussianPerturbation}, we show explicitly that a quartic perturbation of a Gaussian
wavefunction can give $\GM_2^{(3)}=O(\lambda) \neq 0$, illustrating
how GM can detect non-Gaussian corrections of the kind that interactions
can produce.

The same logic gives $\GM_2^{(3)}$ a physical interpretation in qubit
systems. It vanishes for every pure stabilizer state and is invariant
under unitaries acting within each party. A nonzero value therefore
witnesses nonlocal magic.
We next ask how far this agreement between Gaussian and stabilizer states
extends beyond three parties.
At $n=2$, the conjectured bipartition factorization for general $\q$ would imply the same GM identities for stabilizer states. At $\q=4$, $n=3$, the coefficient $1/9$ agrees with the toric-code calculations and random-graph numerical tests reported in Ref.~\cite{Akella:2026rbe}. The four- and five-party key-ring identities in Abelian Chern--Simons theory~\cite{Chang:2026uds} also have the same coefficients at the low replica indices considered here, whereas at $n=3$ no state-independent linear combination of bipartition
entropies reproduces $\GM_3^{(4)}(a)$ for all four-party qutrit
stabilizer states. We discuss these agreements and this specific difference in Sec.~\ref{sec:stabilizer}.

The paper is organized as follows. Section~\ref{sec:setup} sets up the states and the
GM conventions. Section~\ref{sec:fourier} derives the determinant formula.
Section~\ref{sec:collapse} establishes the collapse through the equal-phase sector
decomposition. Section~\ref{sec:n2} treats $n=2$ for arbitrary $\q$.
Section~\ref{sec:explicit} treats $n=3,4$ for general $\q$ and then gives the explicit
four- and five-party reductions, and
Sec.~\ref{sec:nq} shows that the collapse  can fail for $n\ge\q$. 
Section~\ref{sec:NonGaussianPerturbation} shows examples of $\GM_2^{(3)}\neq0$ and $\GM_2^{(4)}(a=1/12)\neq0$  due to a non-Gaussian perturbation.
Section~\ref{sec:stabilizer} compares with stabilizer states, and
Sec.~\ref{sec:discussion} discusses the implications.

\section{Gaussian states and genuine multi-entropy}
\label{sec:setup}

Let parties $A_1,\ldots,A_\q$ partition $N$ bosonic modes, with $N_a$ modes in $A_a$
and $N=\sum_{a=1}^{\q}N_a$.
After local displacements are removed, a normalizable pure Gaussian state has the
wavefunction
\begin{equation}
 \psi(x)=\left(\frac{\det R}{\pi^N}\right)^{1/4}e^{-\frac12x^TWx},
 \qquad W=W^T=R+iJ,\qquad R>0,
 \label{eq:state}
\end{equation}
with $R$ and $J$ real symmetric, where $J$ encodes correlations between positions and momenta. No permutation symmetry is assumed, and $J$ may couple
different parties.

We denote by $\tilde{\q}$ the number of parties after grouping the original $\q$ parties, with $\tilde{\q}=\q$ when no parties are merged. For a $\tilde{\q}$-party pure state, the replicas are labelled by $\br\in G_{\tilde{\q}}=\Z_n^{\tilde{\q}-1}$. With
$e_a$ the $a$th unit vector for $a<\tilde{\q}$ and $e_{\tilde{\q}}=0$, the standard contraction glues the
bra coordinate of party $a$ in replica $\br$ to the ket coordinate in replica
$\br+e_a$. Writing $\zhat_n^{(\tilde{\q})}$ for this contraction of the normalized state, the
multi-entropy is
\begin{equation}
 S_n^{(\tilde{\q})}=-\frac{1}{(n-1)n^{\tilde{\q}-2}}\log\zhat_n^{(\tilde{\q})}
 \label{eq:normalization}
\end{equation}
The normalized replica partition function is $\zhat_n^{(\tilde{\q})}=Z_n^{(\tilde{\q})}/(Z_1^{(\tilde{\q})})^{n^{\tilde{\q}-1}}$. Our normalized wavefunction has $Z_1^{(\tilde{\q})}=1$. Equation~\eqref{eq:normalization} reduces to the R\'enyi entropy for $\tilde{\q}=2$.

Grouping the parties into the blocks of a set partition $\pi$ defines a coarser state
with $\tilde{\q}=|\pi|$ parties and its multi-entropy $S_n^{(|\pi|)}(\pi)$. We write
$S_n^{(\tilde{\q})}[\tau]$ for the sum over all set partitions of the $\q$ parties of block
type $\tau$, using the colon-separated notation of Ref.~\cite{Iizuka:2025caq}; for example
$S_n^{(2)}[2:2]=S_n(A_1A_2)+S_n(A_1A_3)+S_n(A_1A_4)$, where each unordered bipartition is
counted once. Ellipses in a block type denote repeated singleton blocks, whose number
is fixed by the total of $\q$ original parties. GM is a combination
\begin{equation}
\GM_n^{(\q)}=\sum_{\tau}c_\tau S_n^{(|\tau|)}[\tau],
 \qquad c_{[1:\cdots:1]}=1,
 \label{eq:GMgeneral}
\end{equation}
whose coefficients are fixed, up to free parameters, by requiring it to vanish whenever
one party is a pure spectator. For three and four parties \cite{Iizuka:2025ioc},
\begin{align}
 \GM_n^{(3)}&=S_n^{(3)}[1:1:1]-\tfrac12S_n^{(2)}[2:1],\label{eq:GM3}\\
 \GM_n^{(4)}(a)&=S_n^{(4)}[1:1:1:1]-\tfrac13S_n^{(3)}[2:1:1]
 +\tfrac13S_n^{(2)}[3:1]-aI_{3,n}.\label{eq:GM4}
\end{align}
For five parties, we use the free parameter $b$ of
Ref.~\cite{Iizuka:2025caq},
\begin{equation}
 \begin{aligned}
 \GM_n^{(5)}(b)={}&S_n^{(5)}[1:1:1:1:1]-\tfrac14S_n^{(4)}[2:1:1:1]
 +\frac{1+4b}{10}S_n^{(3)}[2:2:1]\\
 &+\frac{1-16b}{20}S_n^{(3)}[3:1:1]
 -\frac{1+4b}{20}S_n^{(2)}[3:2]+bS_n^{(2)}[4:1].
 \end{aligned}
 \label{eq:GM5}
\end{equation}
For pure four-party states we write
\begin{equation}
 I_{3,n}=S_n^{(2)}[3:1]-S_n^{(2)}[2:2],
 \label{eq:I3}
\end{equation}
which is the R\'enyi-$n$ tripartite information of any three of the parties.

With the normalization $c_{[1:\cdots:1]}=1$, spectator cancellation fixes
the pair-merger coefficient to $c_{[2:1:\cdots:1]}=-1/(\q-1)$. To see why this coefficient is fixed, let $A_\q$ be a pure spectator. Then 
the original
$\q$-party term gives
\begin{equation}
S_n^{(\q)}(A_1:\cdots:A_\q)=S_n^{(\q-1)}(A_1:\cdots:A_{\q-1}).
\end{equation}
Merging $A_\q$ with any one of the other $\q-1$ parties gives the same
multi-entropy. Indeed, for each $i=1,\ldots,\q-1$,
\begin{equation}
S_n^{(\q-1)}
  (\ldots:A_i A_\q:\ldots)
= S_n^{(\q-1)}(A_1:\cdots:A_{\q-1}) .
\end{equation}
All other pair mergers leave at most $\q-2$ parties after the spectator
is removed. Spectator cancellation therefore requires the total coefficient
of $S_n^{(\q-1)}(A_1:\cdots:A_{\q-1})$ to vanish, giving
\begin{equation}
1+(\q-1)c_{[2:1:\cdots:1]}=0,
\qquad
c_{[2:1:\cdots:1]}=-\frac{1}{\q-1}.
\end{equation}
Thus every GM family has the same two leading terms,
\begin{equation}
\boxed{
 \GM_n^{(\q)}=S_n^{(\q)}[1:\cdots:1]-\frac1{\q-1}S_n^{(\q-1)}[2:1:\cdots:1]
 +\bigl(\text{terms with at most $\q-2$ parties}\bigr).
 \label{eq:toptwo}
 }
\end{equation}

\section{A determinant formula for all \(\q\) and \(n\)}
\label{sec:fourier}

To evaluate the contraction, collect the \(mN\) real integration variables of the ket
copies, where \(m=n^{\q-1}\), into a vector \(\mathbf x\), and define the permutation \(T\) by
\((T\mathbf x)_a(\br)=x_a(\br+e_a)\). By the gluing rule, the bra coordinates in replica
\(\br\) are \((T\mathbf x)(\br)\), so the contraction is the product of the \(m\) ket
wavefunctions and the \(m\) bra wavefunctions,
\begin{equation}
 \zhat_n^{(\q)}=\int d^{mN}\mathbf x\,\prod_{\br}\psi\bigl(x(\br)\bigr)\,
 \overline{\psi\bigl((T\mathbf x)(\br)\bigr)} .
\end{equation}
The ket factors carry the kernel \(W\), while the bra factors carry its complex conjugate,
\(\overline\psi(y)\propto e^{-\frac12y^T\overline Wy}\). The exponent is therefore
\begin{equation}\label{eq:matrixA}
\begin{aligned}
 -\frac12\sum_{\br}\Bigl[x(\br)^TWx(\br)+(T\mathbf x)(\br)^T\overline W(T\mathbf x)(\br)\Bigr]
 &=-\mathbf x^T\mathcal A\mathbf x,\quad\\
 \mathcal A=\frac12\left[I_m\otimes W+T^T(I_m\otimes\overline W)T\right],
 \end{aligned}
\end{equation}
and the contraction becomes the Gaussian integral
\begin{equation}
 \zhat_n^{(\q)}=\left(\frac{\det R}{\pi^N}\right)^{m/2}\!\int d^{mN}\mathbf x\,
 e^{-\mathbf x^T\mathcal A\mathbf x}
 =\frac{(\det R)^{m/2}}{\sqrt{\det\mathcal A}} .
 \label{eq:bigdet}
\end{equation}
It converges because \(\Rea\mathcal A=\frac12[I_m\otimes R+T^T(I_m\otimes R)T]>0\), and the
prefactor collects the normalization \((\det R/\pi^N)^{1/4}\) of the \(2m\) wavefunctions.

The replica label $\br=(r_1,\ldots,r_{\q-1})$ specifies one of the
$n^{\q-1}$ copies. Since the kernel $\mathcal A$ is invariant under
translations of these labels, we Fourier transform in each of the
$\q-1$ replica directions. We label a Fourier mode by
$\bk=(k_1,\ldots,k_{\q-1})$, where each $k_a$ takes the values
$0,\ldots,n-1$. The corresponding Fourier mode is
\[
f_{\bk}(\br)=m^{-1/2}\omega^{\bk\cdot\br},
\qquad \omega=e^{2\pi i/n}.
\]
The meaning of $k_a$ follows from
$f_{\bk}(\br+e_a)=\omega^{k_a}f_{\bk}(\br)$: shifting by one step
in the replica direction of party $a$ multiplies the mode by
$\omega^{k_a}$. Party $\q$ has no shift, so its phase is $1$ and
we set $k_\q=0$.
Each Fourier sector therefore assigns a
single replica phase to each party, and \(T\) acts on the mode space as
\begin{equation}
 D_{\bk}=\bigoplus_{a=1}^{\q}\omega^{k_a}I_{N_a}.
 \label{eq:Dk}
\end{equation}
Note that the permutation matrix $T$ satisfies $T^n=I_{mN}$, which is the origin of $\omega$ in Eq.~\eqref{eq:Dk}.
A unitary change of basis \(\mathcal F\) brings the kernel to the block form
\begin{equation}
 \mathcal F^\dagger\mathcal A\mathcal F=\bigoplus_{\bk}M_{\bk},\qquad
 M_{\bk}=\frac12\left(W+D_{\bk}^\dagger\overline WD_{\bk}\right),\qquad
 \det\mathcal A=\prod_{\bk}\det M_{\bk}.
 \label{eq:blocks}
\end{equation}
The integration itself remains over real variables; only the determinant is
decomposed. Substituting into Eq.~\eqref{eq:bigdet} gives
\begin{equation}
 \zhat_n^{(\q)}=\frac{(\det R)^{n^{\q-1}/2}}{\prod_{\bk\in G_\q}(\det M_{\bk})^{1/2}},
 \qquad
 S_n^{(\q)}=\frac{1}{2(n-1)n^{\q-2}}\sum_{\bk\in G_\q}\log\frac{\det M_{\bk}}{\det R}.
 \label{eq:general}
\end{equation}
The phase \(\omega^{k_a}\) carried by each party is the structure on which the collapse
of Sec.~\ref{sec:collapse} rests.
An explicit example at $\q=3$, $n=2$ is worked out in Appendix~\ref{app:example}.

Let us discuss the positivity \(\det M_{\bk}>0\) although $M_{\bk}$ need not be Hermitian. Indeed
\(\frac12(M_{\bk}+M_{\bk}^\dagger)=\frac12(R+D_{\bk}^\dagger RD_{\bk})>0\), so every eigenvalue has positive real
part, and \(D_{\bk}^\dagger\overline M_{\bk}D_{\bk}=M_{\bk}\), so the spectrum is closed under complex
conjugation with multiplicities. Real eigenvalues are therefore positive and complex
ones come in conjugate pairs, which gives \(\det M_{\bk}>0\). When  \(\operatorname{Im}\mathcal A\ne0\), deforming \(J\to tJ\) with
\(0\le t\le1\) keeps \(\Rea\mathcal A>0\) and every block determinant positive, so the
positive square root selected at \(t=0\) persists to \(t=1\) in Eq.~\eqref{eq:bigdet}, and the logarithms in $S_n^{(\q)}$ Eq.~\eqref{eq:general} are real.
The zero character has \(M_{\bm0}=R\) so it contributes a factor of
one to \(\zhat_n^{(\q)}\) and zero to \(S_n^{(\q)}\), and \(M_{-\bk}=M_{\bk}^T\), so opposite characters contribute equally. Since the
contraction is the expectation value of a unitary replica permutation,
\(0<\zhat_n^{(\q)}\le1\) and \(S_n^{(\q)}\ge0\).

The full replica determinant is the standard Gaussian
integral~\cite{Harper:2025uui,Camargo:2026xrd}; what Eq.~\eqref{eq:general} adds is its
reduction to blocks for general \(\q\) and \(n\) and for complex kernels.
Equation~\eqref{eq:general} replaces one determinant of size \(n^{\q-1}N\) by
\(n^{\q-1}\) determinants of size \(N\).

The case \(\q=n=3\) shows what changes once the replica index reaches the number of
parties. With three phases available, some characters assign distinct phases to all
three parties. Such a sector is a genuine tripartition of the replica phases: merging any
two parties changes it, so it appears in no two-party term and cannot be cancelled by the
genuine subtraction. For a direct check, take one mode per party and
\(W=I_3+\mathbf1\mathbf1^T\). With \(k_3=0\), the nine characters fall into the following
classes:
\begin{center}
\begin{tabular}{cccc}
\toprule
\(\bk=(k_1,k_2)\) & Phases on \((A,B,C)\) & Type & \(\det M_{\bk}\)\\
\midrule
\((0,0)\) & \((1,1,1)\) & trivial & \(4\)\\
\((1,0),\ (2,0)\) & \((\omega^{k_1},1,1)\) & \(A\,|\,BC\) & \(11/2\)\\
\((0,1),\ (0,2)\) & \((1,\omega^{k_2},1)\) & \(B\,|\,AC\) & \(11/2\)\\
\((1,1),\ (2,2)\) & \((\omega^{k_1},\omega^{k_1},1)\) & \(AB\,|\,C\) & \(11/2\)\\
\((1,2),\ (2,1)\) & all distinct & tripartition & \(25/4\)\\
\bottomrule
\end{tabular}
\end{center}
Hence \(\zhat_3^{(3)}=8192/33275\), and with \(\Tr\rho_A^3=8/11\) for each party,
\begin{equation}
 \GM_3^{(3)}=-\frac14\log\frac{11}{8}+\frac16\log\frac{25}{16}
 =\frac1{12}\log\frac{1250}{1331}\neq0,
 \label{eq:q3n3}
\end{equation}
in agreement with the three-mode result of Ref.~\cite{Camargo:2026xrd}. The first term
comes from the two-phase sectors and is bipartite data; the second comes from the
three-phase sectors and has no counterpart in fewer parties. We have also compared
Eq.~\eqref{eq:general} with direct evaluation of Eq.~\eqref{eq:bigdet} for random complex
kernels with several modes per party.

\section{Equal-phase sectors and the collapse}
\label{sec:collapse}

\subsection{Sectors labelled by equal-phase partitions}

Each Fourier sector of Eq.~\eqref{eq:general} assigns a replica phase $\omega^{k_a}$ to
every party, and $\det M_{\bk}$ depends on $\bk$ only through $D_{\bk}$. Grouping the
parties that carry the same phase defines the equal-phase partition $\sigma(\bk)$ of the
sector. In the table of Sec.~\ref{sec:fourier}, for example, the sector $\bk=(1,1)$ has
$\sigma=\{AB\}\{C\}$, while $\bk=(1,2)$ has $\sigma=\{A\}\{B\}\{C\}$, 
where $k_3=0$ for $C$.

The key observation is that merging two parties with the same phase leaves $D_{\bk}$
unchanged on every mode, and hence leaves $\det M_{\bk}$ unchanged. A sector therefore
contributes, with the same value of $\log(\det M_{\bk}/\det R)$, to the multi-entropy of
every coarse-graining $\pi$ that merges only parties of equal phase, that is, every $\pi$
whose blocks lie within the blocks of $\sigma(\bk)$. In the example, the sector $(1,1)$
contributes to $S_3^{(3)}(A:B:C)$ and to $S_3^{(2)}(AB:C)$, but not to $S_3^{(2)}(A:BC)$,
since $B$ and $C$ carry different phases. The tripartition sector $(1,2)$ contributes only
to $S_3^{(3)}(A:B:C)$. No symmetry of $W$ is needed for any of this.

To turn this into a statement about entropies, collect the sectors by their equal-phase
partition. With $k_\q=0$, define the sector weight
\begin{equation}
B_n(\sigma)=\sum_{\bk:\,\sigma(\bk)=\sigma}\log\frac{\det M_{\bk}}{\det R}.
\end{equation}
For example, take $\q=n=3$ and $\sigma=AB|C$. Since $k_C=0$, the
condition $\sigma(\bk)=AB|C$ requires $k_A=k_B\ne 0$. The only
such modes are $\bk=(1,1)$ and $(2,2)$, so
\begin{equation}
 B_3(AB|C)
 =\log\frac{\det M_{(1,1)}}{\det R}
 +\log\frac{\det M_{(2,2)}}{\det R}.
\end{equation}
Since only $n$ distinct phases are available, no Fourier mode realizes
a partition $\sigma$ with more than $n$ blocks. In that case, the sum
defining $B_n(\sigma)$ is empty and hence equals zero. For the one-block
partition, the only sector is $\bk=\bm{0}$, whose contribution is
$\log(\det M_{\bm{0}}/\det R)=0$. Applying
Eq.~\eqref{eq:general} to a coarse-graining $\pi$ and collecting the sectors that
contribute to it gives
\begin{equation}
 S_n^{(|\pi|)}(\pi)
 =\frac{1}{2(n-1)n^{|\pi|-2}}
\sum_{\sigma\succeq\pi} B_n(\sigma).
 \label{eq:recursion}
\end{equation}
where $\sigma\succeq\pi$ means that $\sigma$ is $\pi$ or a coarsening of it. This
relation can be inverted step by step: for two blocks, $B_n(\pi)=2(n-1)S_n^{(2)}(\pi)$; for three blocks, one subtracts the two-block coarsenings; and so on.
Every sector weight $B_n(\sigma)$ is therefore a state-independent combination of
multi-entropies with at most $|\sigma|$ parties. Equation~\eqref{eq:recursion} translates
statements about sectors into statements about entropies.

\subsection{Low replica index: $n\le\q-2$}

The $\q$-partite multi-entropy is Eq.~\eqref{eq:recursion} for the original partition.
Every sector in it has at most $n$ equal-phase classes, and its weight is a combination
of multi-entropies with at most $n$ parties. Hence, for $n\le\q-2$, already the
$\q$-partite multi-entropy
\begin{equation}
 S_n^{(\q)}(A_1:\cdots:A_\q)\ \text{is a state-independent combination of multi-entropies
 with at most $n$ parties},
 \label{eq:lown}
\end{equation}
and so is every term of GM. At $n=2$ this is the bipartition factorization of
Sec.~\ref{sec:n2}. For $\q=5$, $n=3$, a fit over random Gaussian states confirms that
$S_3^{(5)}$ is reproduced by two- and three-party multi-entropies to machine precision.

\subsection{The cancellation at $n=\q-1$}

At $n=\q-1$ the $\q$-partite multi-entropy contains one new class of sectors, those
using all $n$ phases. With $\q$ parties and $\q-1$ phases, exactly one pair $A_i,A_j$
shares a phase. Such a sector appears in the $\q$-party term of GM, Eq.~\eqref{eq:toptwo},
and in exactly one pair merger, the one joining $A_i$ and $A_j$. Its net coefficient is
\begin{equation}
 \frac{1}{2(n-1)n^{\q-2}}-\frac{1}{\q-1}\,\frac{1}{2(n-1)n^{\q-3}}
 =\frac{1}{2(n-1)n^{\q-2}}\left(1-\frac{n}{\q-1}\right)=0 .
 \label{eq:cancel}
\end{equation}
The merger multiplies the normalization by $n$, and the genuine subtraction divides by
$\q-1=n$; the two factors compensate exactly.

The case $\q=4$, $n=3$ makes this explicit. With $k_D=0$, the $27$ characters
$\bk=(k_A,k_B,k_C)\in\Z_3^3$ fall into the following classes, where $k=1,2$ and labels
are understood modulo three, so that $2k=1$ for $k=2$. The phases are listed on
$(A,B,C,D)$:
\begin{center}
\begin{tabular}{cccccc}
\toprule
\(\bk=(k_A,k_B,k_C)\) & Example phases & Type & Sectors & Mergers & Net\\
\midrule
\((0,0,0)\) & \((1,1,1,1)\) & trivial & \(1\) & -- & --\\[4pt]
\(\begin{array}{c}(k,0,0),\ (0,k,0)\\ (0,0,k),\ (k,k,k)\end{array}\)
 & \((\omega,1,1,1)\) & \(3+1\) & \(8\) & \(3\) & \(-2\)\\[12pt]
\(\begin{array}{c}(k,k,0),\ (k,0,k)\\ (0,k,k)\end{array}\)
 & \((\omega,\omega,1,1)\) & \(2+2\) & \(6\) & \(2\) & \(-1\)\\[12pt]
\(\begin{array}{c}(k,k,2k),\ (k,2k,k)\\ (2k,k,k),\ (0,k,2k)\\ (k,0,2k),\ (k,2k,0)\end{array}\)
 & \((\omega,\omega,\omega^2,1)\) & \(2+1+1\) & \(12\) & \(1\) & \(0\)\\
\bottomrule
\end{tabular}
\end{center}
The column ``Mergers'' counts the three-party coarse-grainings 
for $S_3^{(3)}[2{:}1{:}1]$ 
in which a sector
appears, namely the mergers of two parties with the same phase; for example, the sector
$(1,0,0)$ appears in the mergers of $BC$, $BD$ and $CD$. The last column is the
coefficient of the sector in
$36\bigl(S_3^{(4)}[1{:}1{:}1{:}1]-\frac13S_3^{(3)}[2{:}1{:}1]\bigr)$, equal to one minus the
number of pair mergers. The twelve sectors that use all three phases, of type $2+1+1$,
cancel. The remaining sectors survive, but each has only two equal-phase classes and is
bipartite data: a $3+1$ sector also appears in its single $[3{:}1]$ cut, and a $2+2$
sector in its single $[2{:}2]$ cut. Section~\ref{sec:explicit} uses this table to obtain
the explicit four-party identity.

Every surviving sector has at most $\q-2$ classes and is, by Eq.~\eqref{eq:recursion},
a combination of multi-entropies with at most $\q-2$ parties. Together with
Eq.~\eqref{eq:lown}, this establishes the collapse: for a finite-mode pure bosonic
Gaussian state, any $\q\ge3$ and any integer $2\le n<\q$, $\GM_n^{(\q)}$ is a linear
combination of $n$th R\'enyi multi-entropies of partitions into at most $\q-2$ parties,
with coefficients independent of the state. The statement holds for every value of the
free parameters in the definition of GM, since those multiply terms that already have
at most $\q-2$ parties. For $\q=3$ and $n=2$ the reduction is onto a single party, and
$\GM_2^{(3)}=0$, as found in Ref.~\cite{Camargo:2026xrd}. By contrast, at $\q=n=3$ the
tripartition sectors of Sec.~\ref{sec:fourier} have no merger to cancel against, which is
why $\GM_3^{(3)}\neq0$ in Eq.~\eqref{eq:q3n3}.

\section{Replica index two}
\label{sec:n2}

At $n=2$ each nontrivial character is a sign pattern $s_a=\pm1$ 
for $1\le a<\q$
with $s_\q=+1$, and it
separates the parties into $X_s=\bigcup_{s_a=-1}A_a$ and its complement. Fixing
$s_\q=+1$ selects one representative of each of the $2^{\q-1}-1$ unordered
bipartitions. The same formula for two parties $X_s:X_s^c$ gives
$\Tr\rho_{X_s}^2=\sqrt{\det R/\det M_s}$. Using $S_2^{(2)}(X)=-\log\Tr\rho_X^2$ and the normalization
$S_2^{(\q)}=-2^{2-\q}\log\zhat_2^{(\q)}$ from
Eq.~\eqref{eq:normalization}, we obtain 
\begin{equation}
 \zhat_2^{(\q)}=\prod_{\{X,X^c\}}\Tr\rho_X^2,\qquad
 S_2^{(\q)}=\frac{1}{2^{\q-2}}\sum_{\{X,X^c\}}S_2^{(2)}(X).
 \label{eq:bipsum}
\end{equation}
For a real kernel $M_s=W_{X_s}\oplus W_{X_s^c}$, while for a complex kernel the blocks
are coupled by $iJ_{X_s,X_s^c}$, so Eq.~\eqref{eq:bipsum} is a statement about
purities, not about a factorized kernel. Applying it to every coarse-graining expresses
every multi-entropy at $n=2$ through the bipartition entropies of the original parties.
This does not mean that the state lacks multipartite entanglement; for these Gaussian states, all multi-entropies at $n=2$ are fully
determined by the bipartition purities.

The resulting form of GM is fixed by spectator cancellation alone. Since the
coefficients $c_\tau$ in Eq.~\eqref{eq:GMgeneral} depend only on block types, Eq.~\eqref{eq:bipsum} gives
\begin{equation}
 \GM_2^{(\q)}=\sum_{k=1}^{\lfloor\q/2\rfloor}u_k\,S_2^{(2)}[\q-k:k],
\end{equation}
and it is convenient to define $u_k$ for all $1\le k\le\q-1$ with $u_k=u_{\q-k}$. Now
let $A_\q$ be a pure spectator. A bipartition of the $\q$ parties is then labelled by
the side $Y\subseteq\{A_1,\ldots,A_{\q-1}\}$ not containing $A_\q$, and its entropy is
the entropy $g(Y)$ of $Y$ in the remaining $(\q-1)$-party state, with
$g(Y)=g(Y^c)$ and $g$ of the full set equal to zero. 
Since $A_\q$ is a pure spectator, the defining cancellation condition
for GM gives
\begin{equation}
\GM_2^{(\q)}=\sum_Y u_{|Y|}\,g(Y)=0.
\end{equation}
Spectator cancellation holds as an identity among
the multi-entropies of the remaining state, and hence in the independent cut entropies
$g$. Pairing $Y$ with its complement among the $\q-1$ parties, it requires
\begin{equation}
\label{ukuqm1mk}
 u_k+u_{\q-1-k}=0,\qquad 1\le k\le\q-2 .
\end{equation}
In the original $\q$-party bipartition, a side with $\q-1-k$ parties
has $k+1$ parties on the other side. Since both sides label the same cut,
$u_{\q-1-k}=u_{k+1}$. Combining this with Eq.~\eqref{ukuqm1mk}, we obtain the recurrence relation $u_k+u_{k+1}=0$. Thus, we obtain $u_k=(-1)^{k+1}u_1$, and together with $u_k=u_{\q-k}$, $(-1)^\q=1$ unless $u_1=0$.
Therefore
\begin{equation}
\boxed{
 \GM_2^{(\q)}=\begin{cases}
 0, & \q\ \text{odd},\\[4pt]
 u_1 \displaystyle\sum_{k=1}^{\q/2}(-1)^{k+1}S_2^{(2)}[\q-k:k]
 =u_1 \,I_{\q-1,2}, & \q\ \text{even},
 \end{cases}
 }
 \label{eq:n2result}
\end{equation}
where $I_{\q-1,2}=\sum_{\emptyset\ne Y\subseteq\{A_1,\ldots,A_{\q-1}\}}(-1)^{|Y|+1}S^{(2)}_2(Y)$
is the R\'enyi-2 $(\q-1)$-partite information, which for even $\q$ and a pure state is
independent of which party is omitted. The coefficient $u_1$ is fixed by the definition of GM, including $c_{[1:\cdots:1]}=1$. For the families above,
\begin{equation}
 \begin{aligned}
 \GM_2^{(4)}(a)&=\left(\frac1{12}-a\right)I_{3,2},\qquad
 \GM_2^{(5)}(b)=0.
 \end{aligned}
 \label{eq:n2examples}
\end{equation}
Generic states do not satisfy Eq.~\eqref{eq:bipsum}; for a random three-party or
five-party pure state, $\GM_2^{(3)}$ and $\GM_2^{(5)}$ are nonzero.

The four-party result can also be read off directly. Writing $U=S_2^{(2)}[3:1]$ and
$V=S_2^{(2)}[2:2]$, Eq.~\eqref{eq:bipsum} gives $S_2^{(4)}[1:1:1:1]=\frac14(U+V)$. Each of
the six pair mergers is a three-party state, and $S_2^{(2)}(A_1)$ appears in the three
mergers that leave $A_1$ alone, while the cut $A_1A_2|A_3A_4$ appears in the mergers of
$A_1A_2$ and of $A_3A_4$. Hence $S_2^{(3)}[2:1:1]=\frac12(3U+2V)$, and
\begin{equation}
 \GM_2^{(4)}(a)=\tfrac14(U+V)-\tfrac16(3U+2V)+aV+\left(\tfrac13-a\right)U
 =\left(\tfrac1{12}-a\right)(U-V).
\end{equation}

\section{Replica indices three and four}
\label{sec:explicit}

The general argument of Sec.~\ref{sec:collapse} applies at fixed replica index to
arbitrary party number. More precisely, for $\q\ge4$ and $2\le n<\q$, GM reduces to
multi-entropies of at most $\min(n,\q-2)$ parties, with state-independent coefficients.
All reduced multi-entropies are evaluated at the same replica index and on partitions
obtained by grouping the original parties. We first spell out this bound for $n=3,4$
and then derive the explicit four- and five-party coefficients.

\subsection{Replica index three for general party number}

At $n=3$, the available phases are $1,\omega,\omega^2$, with $\omega^3=1$. Every
equal-phase partition therefore has at most three blocks. Equation~\eqref{eq:recursion}
and its inverse express all sector weights through two- and three-party
multi-entropies. Consequently, for every $\q\ge5$, both $S_3^{(\q)}$ and
$\GM_3^{(\q)}$ reduce to two- and three-party data, irrespective of how large $\q$ is.
The coefficients follow from the same partition recursion and the defining weights of GM.

For $\q=4$, the additional cancellation at $n=\q-1$ removes every three-phase sector
from GM. Thus $\GM_3^{(4)}$ reduces further to bipartition entropies, giving
Eq.~\eqref{eq:q4n3} below. The general bound at $n=3$ is therefore two parties for
$\q=4$ and at most three parties for every $\q\ge5$.

\subsection{Replica index four for general party number}

At $n=4$, the available phases are $1,i,-1,-i$, so equal-phase partitions have at most
four blocks. The same recursion expresses their weights through multi-entropies of
at most four parties. For every $\q\ge6$, both $S_4^{(\q)}$ and $\GM_4^{(\q)}$
therefore reduce to two-, three- and four-party data with state-independent
coefficients.

At $\q=5$, every four-phase assignment has exactly one equal-phase pair. Its
contribution cancels against the unique merger of that pair, leaving only two- and
three-party data in $\GM_4^{(5)}$. This is the explicit benchmark in
Eq.~\eqref{eq:q5n4K} below. Thus the general bound at $n=4$ is three parties for
$\q=5$ and at most four parties for every $\q\ge6$.

\subsection{Four parties at $n=3$}

The table in Sec.~\ref{sec:collapse} contains all the counting needed at $\q=4$, $n=3$.
Write $T_{211}=S_3^{(3)}[2{:}1{:}1]$, $U=S_3^{(2)}[3{:}1]$ and $V=S_3^{(2)}[2{:}2]$. With
the normalizations $36$, $12$ and $4$ for four, three and two parties, the combination
$12T_{211}-8U-4V$ counts every nontrivial sector exactly once. From the table, a $2+1+1$
sector appears in one merger and in no cut; a $3+1$ sector appears in three mergers and
in one $[3{:}1]$ cut, and is counted $3-2=1$ time; a $2+2$ sector appears in two mergers
and in one $[2{:}2]$ cut, and is counted $2-1=1$ time. Hence
\begin{equation}
 S_3^{(4)}=\tfrac13T_{211}-\tfrac29U-\tfrac19V,
\end{equation}
and substitution into Eq.~\eqref{eq:GM4} gives the $n=3$ identity. Combining it with the
$n=2$ result in Eq.~\eqref{eq:n2examples}, we obtain the unified four-party Gaussian
identity
\begin{equation}
 \boxed{\GM_n^{(4)}(a)=\left(\frac{n^2-3n+3}{3n^2}-a\right)I_{3,n},\qquad 2\le n<4.}
 \label{eq:q4n3}
\end{equation}
This identity holds for arbitrary finite-mode pure bosonic Gaussian states, without
permutation symmetry. At $n=2$ and $n=3$, the coefficients are $1/12-a$ and $1/9-a$,
respectively. For one mode per party with $R=\mathrm{diag}(1,2,3,4)$, $J_{ii}=0$ and
$(J_{12},J_{13},J_{14},J_{23},J_{24},J_{34})=(1,2,-1,-1,3,1)$, direct evaluation of
Eq.~\eqref{eq:bigdet}, including the $108\times108$ four-party kernel, gives
$\GM_3^{(4)}(0)=0.0045909994981$ and $I_{3,3}/9=0.0045909994981$. 
See also Appendix~\ref{app:NumericalCheck} for another numerical example.

\subsection{Five parties at $n=3$ and $n=4$}

For five parties the analogous statement involves a single combination of two- and
three-party data. Following Ref.~\cite{Chang:2026uds}, we write it as
the derivative with respect to the free parameter $b$:
\begin{equation}
 \begin{aligned}
 \partial_b\GM_n^{(5)}
 ={}&\tfrac25S_n^{(3)}[2:2:1]-\tfrac45S_n^{(3)}[3:1:1]\\
 &-\tfrac15S_n^{(2)}[3:2]+S_n^{(2)}[4:1].
 \end{aligned}
 \label{eq:dGM5}
\end{equation}
Among combinations of the types $[2:2:1]$, $[3:1:1]$, $[3:2]$ and $[4:1]$ with
permutation-symmetric coefficients, this is, up to normalization, the only one that
cancels when a party is a pure spectator. It is independent of $b$, and
$\GM_n^{(5)}(b)=\GM_n^{(5)}(0)+b\,\partial_b\GM_n^{(5)}$.
Comparing sector weights term by term using Eq.~\eqref{eq:recursion}, and including the $n=2$ result of Sec.~\ref{sec:n2}, we obtain the unified five-party Gaussian identity
\begin{equation}
 \boxed{\GM_n^{(5)}(b)=\left(b+\frac{n-1}{2n^2}\right)\partial_b\GM_n^{(5)},\qquad 2\le n<5.}
 \label{eq:q5}
\end{equation}
This identity holds for arbitrary finite-mode pure bosonic Gaussian states, without permutation symmetry. At $n=3$ and $n=4$, the coefficients are $b+1/9$ and $b+3/32$, respectively; the corresponding choices $b=-1/9$ and $b=-3/32$ make GM vanish for every Gaussian state. At $n=2$, both sides vanish identically. See Appendix~\ref{app:NumericalCheck} for a numerical example.

The case $n=4$ illustrates the general cancellation of Sec.~\ref{sec:collapse}. Write
$S[\tau]=S_4^{(|\tau|)}[\tau]$ and consider the five- and four-party part of
Eq.~\eqref{eq:GM5}, $K=S[1:1:1:1:1]-\frac14S[2:1:1:1]$. The normalizations
$2(n-1)n^{\tilde{\q}-2}$ are $384$, $96$, $24$ and $6$ for $\tilde{\q}=5,4,3,2$. An assignment with phases
$(i,-1,-i,1,1)$ on $(A,B,C,D,E)$ appears in the five-party term and in the single
merger $A:B:C:DE$, with net coefficient $\frac1{384}-\frac14\cdot\frac1{96}=0$, and every
four-phase assignment has this form. In $384K$, an assignment enters once from the
five-party term and with a minus sign for each pair 
in $S[2:1:1:1]$ 
that can be merged without changing
its phases:
\begin{center}
\begin{tabular}{lrr}
\toprule
Equal-phase classes & Equal-phase pairs & Weight in $384K$\\
\midrule
$2+1+1+1$ & 1 & 0\\
$3+1+1$ & 3 & $-2$\\
$2+2+1$ & 2 & $-1$\\
$4+1$ & 6 & $-5$\\
$3+2$ & 4 & $-3$\\
\bottomrule
\end{tabular}
\end{center}
With $B[\tau]$ the sum of sector weights of type $\tau$, this gives
$384K=-2B[3:1:1]-B[2:2:1]-5B[4:1]-3B[3:2]$. The two-block weights are $B[4:1]=6S[4:1]$ and
$B[3:2]=6S[3:2]$. For the three-block types, Eq.~\eqref{eq:recursion} gives
$24S[3:1:1]=B[3:1:1]+4B[4:1]+B[3:2]$ and $24S[2:2:1]=B[2:2:1]+3B[4:1]+3B[3:2]$, since a fixed
$4|1$ cut splits as $3+1+1$ in four ways and as $2+2+1$ in three ways, while a fixed
$3|2$ cut gives one partition of type $3+1+1$ and three of type $2+2+1$. Therefore
\begin{equation}
 \begin{aligned}
 S[1:1:1:1:1]-\tfrac14S[2:1:1:1]
 ={}&-\tfrac18S[3:1:1]-\tfrac1{16}S[2:2:1]\\
 &+\tfrac3{32}S[4:1]+\tfrac1{32}S[3:2],
 \end{aligned}
 \label{eq:q5n4K}
\end{equation}
and adding the remaining terms of Eq.~\eqref{eq:GM5} reproduces Eq.~\eqref{eq:q5} at
$n=4$. We have confirmed Eqs.~\eqref{eq:q4n3}, \eqref{eq:q5} and \eqref{eq:q5n4K} for
random complex kernels with unequal numbers of modes per party.

\section{Collapse can fail for $n\ge\q$}
\label{sec:nq}

The collapse is a statement about integer replica indices below the number of parties.
Once $n\ge\q$, sectors in which all $\q$ parties carry distinct phases exist. They
appear only in the $\q$-party multi-entropy and are not cancelled by any merger. The absence of this cancellation alone does not rule out a linear
identity. For $\q=n=3$, however, we can rule one out explicitly.
Suppose that $\GM_3^{(3)}=c_A S_3(A)+c_B S_3(B)+c_C S_3(C)$ for every
pure Gaussian state. Take an entangled two-mode squeezed state on $A,B$
and a vacuum on $C$. Then GM vanishes by spectator cancellation, while
$S_3(A)=S_3(B)>0$ and $S_3(C)=0$, so $c_A+c_B=0$. Taking $A$ or $B$
as the spectator likewise gives $c_B+c_C=c_A+c_C=0$. Thus all three
coefficients vanish, in contradiction with Eq.~\eqref{eq:q3n3}. 

For four parties we test whether the four- and three-party part of
Eq.~\eqref{eq:GM4}, $S_n^{(4)}[1:1:1:1]-\frac13S_n^{(3)}[2:1:1]$, is a fixed linear
combination of the seven bipartition entropies at the same $n$. Fitting such a
combination over $150$ random complex kernels with one mode per party, the relative
residual is at the level of $10^{-15}$ for $n=2,3$, as Eqs.~\eqref{eq:n2examples} and
\eqref{eq:q4n3} require, but $3\times10^{-3}$ for $n=4$ and $5\times10^{-3}$ for $n=5$.
Even allowing all three-party multi-entropies in the fit leaves a nonzero residual for
$S_n^{(4)}$ at $n=4,5$, while the fit is exact at $n=2,3$.
At $n=4,5$, these fits provide numerical evidence against a
state-independent linear reduction of four-party GM to two- and
three-party multi-entropies at the same replica index. 

\section{Breakdown of the collapse through a non-Gaussian perturbation}\label{sec:NonGaussianPerturbation}

In this section, we present  simple examples of $\text{GM}_2^{(3)}\ne0$ and $\GM_2^{(4)}(a=1/12)\ne0$ through a non-Gaussian perturbation. Using a first-order approximation for the non-Gaussian perturbation, we analytically derive the first order perturbation and numerically examine the validity of this approximation.

\subsection{Analytical derivation of $\text{GM}_2^{(3)}\ne0$ using the first-order approximation}
As a simple example, let us consider
\begin{align}\label{Wq3}
   W= 
\begin{pmatrix}
 2 & 1 & 1 \\
 1 & 2 & 1 \\
 1 & 1 & 2 
\end{pmatrix},
\end{align}
for $\q=3, N_A=N_B=N_C=1$. We analyze the following density matrix with a small non-Gaussian perturbation
\begin{align}\label{eq:PerturbedGaussian}
\begin{split}
\rho_\lambda(\mathbf{x},\mathbf{x}')&=N(\lambda)e^{-\frac{1}{2}\mathbf{x}^TW\mathbf{x}-\frac{1}{2}\mathbf{x}'^TW\mathbf{x}'-\frac{1}{2}\lambda(c^4+c'^4)},\\
\mathbf{x}&=(a,b,c)^T,\;\;\; \mathbf{x}'=(a',b',c')^T,
\end{split}
\end{align}
where $\lambda\ge0$ is a small parameter for the non-Gaussian perturbation, and $N(\lambda)$ is the normalization factor such that
\begin{align}
\int d^{3}\mathbf x \,\rho_\lambda(\mathbf{x},\mathbf{x})=1.
\end{align}

In the Gaussian integral, the main contribution comes from the integral near $\mathbf{x}=0$. Thus, for small $\lambda\ge0$, we assume the first-order approximation
\begin{align}\label{eq:firstorderapp}
e^{-\frac{1}{2}\lambda(c^4+c'^4)}=1-\frac{1}{2}\lambda(c^4+c'^4)+O(\lambda^2),
\end{align}
and evaluate the first-order terms for $\lambda$ in $\text{GM}_2^{(3)}$. We will numerically verify the validity of this assumption in the next subsection. To compute the first-order terms, we use the following formula
\begin{align}\label{eq:GaussianFormula4}
    \int d^{3m} \mathbf{x}\; x_ix_jx_kx_le^{-\mathbf x^T\mathcal A\mathbf x}=\frac{\pi^{3m/2}}{4\sqrt{\det \mathcal A}}\left[\left(\mathcal{A}^{-1}\right)_{ij}\left(\mathcal{A}^{-1}\right)_{kl}+\left(\mathcal{A}^{-1}\right)_{ik}\left(\mathcal{A}^{-1}\right)_{jl}+\left(\mathcal{A}^{-1}\right)_{il}\left(\mathcal{A}^{-1}\right)_{jk}\right],
\end{align}
where $\mathcal{A}^{-1}$ is the inverse matrix of $\mathcal{A}$, and $x_i$ is the $i$-th component of $\mathbf{x}$.

By using Eqs.~\eqref{eq:firstorderapp} and \eqref{eq:GaussianFormula4}, we obtain the first order terms as follows
\begin{align}
    \frac{N(\lambda)}{N(0)}&=1+\frac{27}{64}\lambda+O(\lambda^2),\\
    \frac{\zhat_2^{(3)}(\lambda)}{\zhat_2^{(3)}(0)}&=1+\frac{335}{768}\lambda+O(\lambda^2),\label{eq:PertNZGM}\\
    \frac{\zhat_2^{(2)}(AB:C;\lambda)}{\zhat_2^{(2)}(AB:C;0)}&=1+\frac{33}{128}\lambda+O(\lambda^2),\\
    \frac{\zhat_2^{(2)}(AC:B;\lambda)}{\zhat_2^{(2)}(AC:B;0)}= \frac{\zhat_2^{(2)}(BC:A;\lambda)}{\zhat_2^{(2)}(BC:A;0)}&=1+\frac{35}{384}\lambda+O(\lambda^2),
\end{align}
where $\zhat_2^{(\tilde{\q})}(\lambda)$ is the replica partition function of $\rho_\lambda(\mathbf{x},\mathbf{x}')$ \eqref{eq:PerturbedGaussian}. Substituting them into $\text{GM}_2^{(3)}(\lambda)$, we obtain the first order term in $\text{GM}_2^{(3)}(\lambda)$
\begin{align}\label{eq:GMPerturbedGaussian}
\begin{split}
    \text{GM}_2^{(3)}(\lambda)&=-\frac{1}{2}\log \left(\frac{\zhat_2^{(3)}(\lambda)}{\zhat_2^{(2)}(AB:C;\lambda)\zhat_2^{(2)}(AC:B;\lambda)\zhat_2^{(2)}(BC:A;\lambda)}\right)\\
    &=-\frac{1}{2}\left(\frac{335}{768}-\frac{33}{128}-\frac{35}{384}-\frac{35}{384}\right)\lambda+O(\lambda^2)=\frac{1}{512}\lambda+O(\lambda^2),
    \end{split}
\end{align}
where we use
\begin{align}
    \text{GM}_2^{(3)}(0)&=-\frac{1}{2}\log \left(\frac{\zhat_2^{(3)}(0)}{\zhat_2^{(2)}(AB:C;0)\zhat_2^{(2)}(AC:B;0)\zhat_2^{(2)}(BC:A;0)}\right)=0,
\end{align}
for the unperturbed Gaussian state. Eq.~\eqref{eq:GMPerturbedGaussian} shows that the collapse $\text{GM}_2^{(3)}(0)=0$ of Gaussian states can be broken by a small non-Gaussian perturbation as $\text{GM}_2^{(3)}(\lambda)\ne0$.

\subsection{Numerical check of $\text{GM}_2^{(3)}\ne0$ through a non-Gaussian perturbation}

To verify the first-order approximation of the previous section, we can perform a numerical analysis for the same density matrix with the small non-Gaussian perturbation~\eqref{eq:PerturbedGaussian}, defined by the same matrix $W$~\eqref{Wq3} for $\mathtt{q}=3$ and $N_{A}=N_{B}=N_{C}=1$.

\begin{figure}[ht]
    \centering
    \begin{tabular}{cc}
        \includegraphics[width=0.45\textwidth]{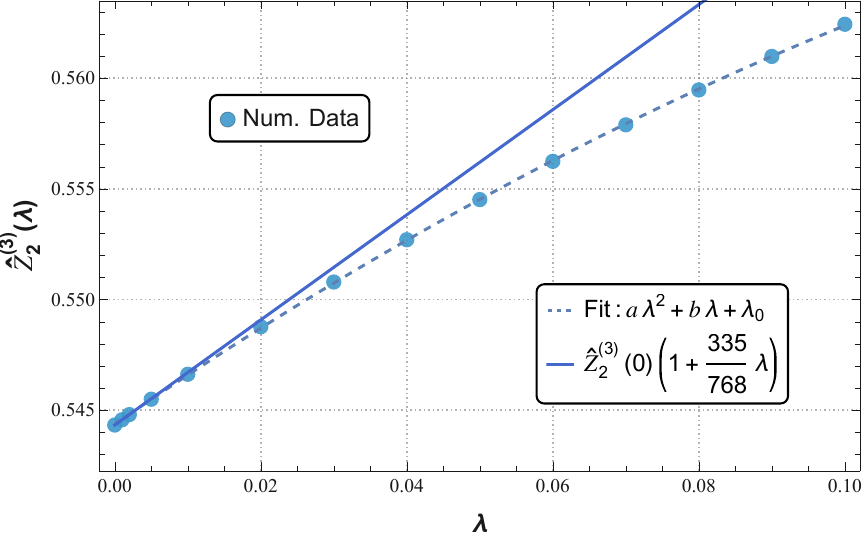} & 
        \includegraphics[width=0.45\textwidth]{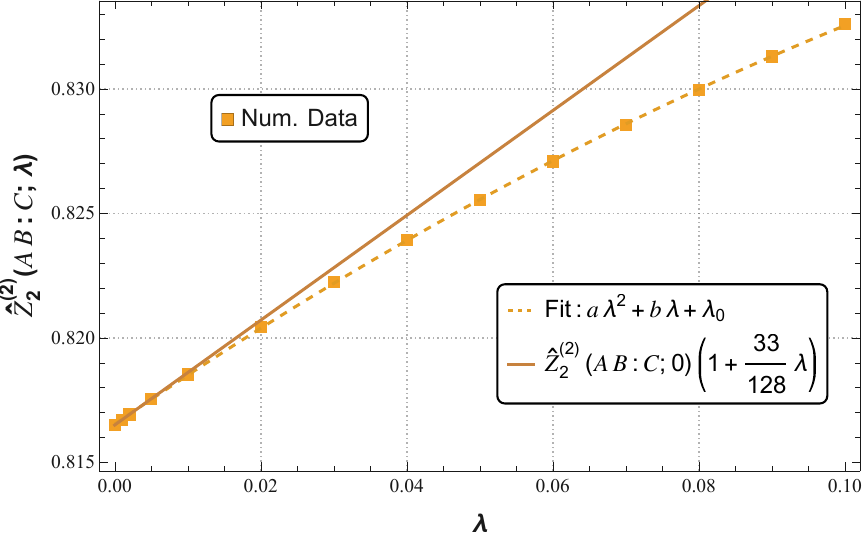} \\
      \includegraphics[width=0.45\textwidth]{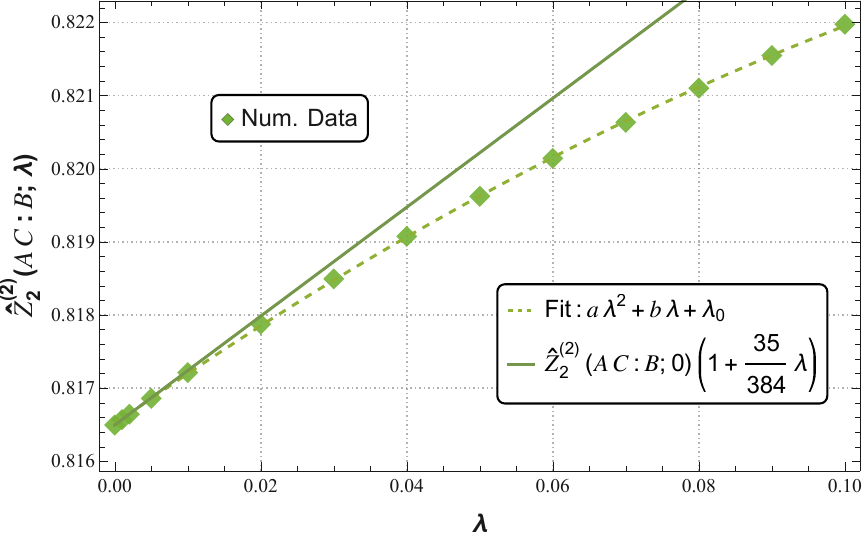}& 
        \includegraphics[width=0.45\textwidth]{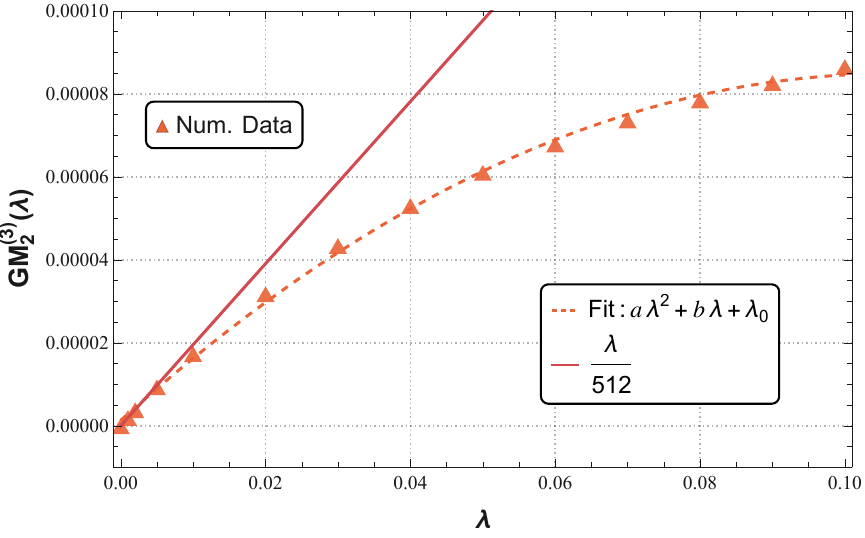}  \\
    \end{tabular}
     \caption{Numerical plots of $\zhat_2^{(\tilde{\q})}(\lambda)$ and $\text{GM}_2^{(3)}(\lambda)$.}
\label{fig:PertGMq3n2andZqn}
\end{figure}

To reduce the numerical errors, we first perform the corresponding integrals over the degrees of freedom of subsystems $A,B$, which can be performed exactly using the Gaussian integral formula, leaving only the integrals over the subsystem $C$ to be performed numerically. Figure~\ref{fig:PertGMq3n2andZqn} displays a comparison between the numerical values, obtained through this numerical integration, a quadratic fit of such results, and the first-order results~\eqref{eq:PertNZGM}-\eqref{eq:GMPerturbedGaussian}.

The quadratic numerical fits of the results are given by
\begin{align}\label{eq:PertNZGMNum}
 \zhat_2^{(3)}(\lambda)^{\mathrm{n.\,fit}}&=- 
 0.4604 \lambda^2 + 0.2261 \lambda+0.5444 ,\\
    \zhat_2^{(2)}(AB:C;\lambda)^{\mathrm{n.\,fit}}&= - 
 0.4056 \lambda^2 + 0.2006 \lambda+ 0.8165 ,\\
    \zhat_2^{(2)}(AC:B;\lambda)^{\mathrm{n.\,fit}}= \zhat_2^{(2)}(BC:A;\lambda)^{\mathrm{n.\,fit}}&=- 
 0.1577 \lambda^2+ 0.0702 \lambda+0.8165  ,\\
    \text{GM}_2^{(3)}(\lambda)^{\mathrm{n.\,fit}}&=- 
 0.0074 \lambda^2+ 0.0016 \lambda+1.2950*10^{-6}  .
\end{align}
From Fig.~\ref{fig:PertGMq3n2andZqn} it can be seen that the first order-results discussed in the previous section are a good approximation of the numerical results for a range $0\leq \lambda \lesssim 1/100$, after which point, higher-order corrections are necessary to account for the $1/100<\lambda$ regime.

\subsection{Analytical derivation of $\GM_2^{(4)}(a=1/12)\ne0$ using the first-order approximation}

Next, let us consider 
\begin{align}\label{eq:PerturbedGaussianq4}
\begin{split}
\rho_\lambda(\mathbf{x},\mathbf{x}')&=N(\lambda)e^{-\frac{1}{2}\mathbf{x}^TW\mathbf{x}-\frac{1}{2}\mathbf{x}'^TW\mathbf{x}'-\frac{1}{2}\lambda(d^4+d'^4)},\\
\mathbf{x}&=(a,b,c,d)^T,\;\;\; \mathbf{x}'=(a',b',c',d')^T,\\
   W&= 
\begin{pmatrix}
 2 & 1 & 1 &1 \\
 1 & 2 & 1 &1 \\
 1 & 1 & 2 &1 \\
 1 & 1 & 1 &2 \\
\end{pmatrix},
\end{split}
\end{align}
for $\q=4, N_A=N_B=N_C=N_D=1$. Under the following first-order approximation 
\begin{align}
e^{-\frac{1}{2}\lambda(d^4+d'^4)}=1-\frac{1}{2}\lambda(d^4+d'^4)+O(\lambda^2),
\end{align}
we obtain the first order terms as follows
\begin{align}
\label{eq:}
    \frac{N(\lambda)}{N(0)}&=1+\frac{12}{25}\lambda+O(\lambda^2),\\
    \frac{\zhat_2^{(4)}(\lambda)}{\zhat_2^{(4)}(0)}&=1+\frac{12189}{12800}\lambda+O(\lambda^2), \label{eq:PertNZGMq4}\\
    \frac{\zhat_2^{(3)}(AB:C:D;\lambda)}{\zhat_2^{(3)}(AB:C:D;0)}=\frac{\zhat_2^{(3)}(AC:B:D;\lambda)}{\zhat_2^{(3)}(AC:B:D;0)}=\frac{\zhat_2^{(3)}(BC:A:D;\lambda)}{\zhat_2^{(3)}(BC:A:D;0)}&=1+\frac{2059}{3840}\lambda+O(\lambda^2),\\
    \frac{\zhat_2^{(3)}(AD:B:C;\lambda)}{\zhat_2^{(3)}(AD:B:C;0)}=\frac{\zhat_2^{(3)}(BD:A:C;\lambda)}{\zhat_2^{(3)}(BD:A:C;0)}=\frac{\zhat_2^{(3)}(CD:A:B;\lambda)}{\zhat_2^{(3)}(CD:A:B;0)}&=1+\frac{259}{960}\lambda+O(\lambda^2),\\
    \frac{\zhat_2^{(2)}(AB:CD;\lambda)}{\zhat_2^{(2)}(AB:CD;0)}=\frac{\zhat_2^{(2)}(AC:BD;\lambda)}{\zhat_2^{(2)}(AC:BD;0)}=\frac{\zhat_2^{(2)}(AD:BC;\lambda)}{\zhat_2^{(2)}(AD:BC;0)}&=1+\frac{23}{150}\lambda+O(\lambda^2),\\
      \frac{\zhat_2^{(2)}(ABD:C;\lambda)}{\zhat_2^{(2)}(ABD:C;0)}=\frac{\zhat_2^{(2)}(ACD:B;\lambda)}{\zhat_2^{(2)}(ACD:B;0)}=\frac{\zhat_2^{(2)}(BCD:A;\lambda)}{\zhat_2^{(2)}(BCD:A;0)}&=1+\frac{189}{3200}\lambda+O(\lambda^2),\\
    \frac{\zhat_2^{(2)}(ABC:D;\lambda)}{\zhat_2^{(2)}(ABC:D;0)}&=1+\frac{261}{800}\lambda+O(\lambda^2)~\label{eq:PertNZGMq4final},
\end{align}
where $\zhat_2^{(\tilde{\q})}(\lambda)$ is the replica partition function of $\rho_\lambda(\mathbf{x},\mathbf{x}')$ \eqref{eq:PerturbedGaussianq4}. Substituting them into $\GM_2^{(4)}(a=1/12)$ \eqref{eq:GM4}, we obtain
\begin{align}
\begin{split}\label{eq:PertLinGMq4n2}
    \GM_2^{(4)}(a=1/12;\lambda)&=S_2^{(4)}[1:1:1:1]-\tfrac13S_2^{(3)}[2:1:1]
 +\tfrac14S_2^{(2)}[3:1]+\tfrac{1}{12}S_2^{(2)}[2:2]\\
 &=\left(-\frac{12189}{51200}+\frac{619}{1536}-\frac{1611}{12800}-\frac{23}{600}\right)\lambda+O(\lambda^2)=\frac{113}{153600}\lambda+O(\lambda^2),
 \end{split}
\end{align}
which shows that the collapse $\GM_2^{(4)}(a=1/12)=0$ of Gaussian states can be broken by a small non-Gaussian perturbation, as $\GM_2^{(4)}(a=1/12;\lambda)\ne0$.

One can straightforwardly generalize this first order analysis to the second order approximation. By using the following formula
\begin{align}
\begin{split}
    &\int d^{4m}\mathbf{x}\, \left(\sum_{i=1}^{k}x_i^4\right)^2 e^{-\mathbf{x}^T\mathcal A\mathbf{x}}\\
    ={}&\frac{\pi^{2m}}{16\sqrt{\det \mathcal A}} \Bigg[ 105\sum_{i=1}^{k}(\mathcal A^{-1}_{ii})^4+2\sum_{1\leq i<j\leq k} \left( 9(\mathcal A^{-1}_{ii})^2(\mathcal A^{-1}_{jj})^2 +72(\mathcal A^{-1}_{ii})(\mathcal A^{-1}_{jj})(\mathcal A^{-1}_{ij})^2 +24(\mathcal A^{-1}_{ij})^4 \right) \Bigg],
    \end{split}
\end{align}
we evaluate $\GM_2^{(4)}(a=1/12;\lambda)$ of $\rho_\lambda(\mathbf{x},\mathbf{x}')$ \eqref{eq:PerturbedGaussianq4} up to the second order as follows
\begin{align}
\label{eq:GMq4n2LambdaSq}
\GM_2^{(4)}(a=1/12;\lambda)&=\frac{113 \lambda }{153600}-\frac{5039363 \lambda ^2}{737280000}+O\left(\lambda ^3\right).
\end{align}

\subsection{Numerical check of $\text{GM}_2^{(4)}\ne0$ through a non-Gaussian perturbation}

\begin{figure}[ht]
    \centering
    \begin{tabular}{cc}
        \includegraphics[width=0.45\textwidth]{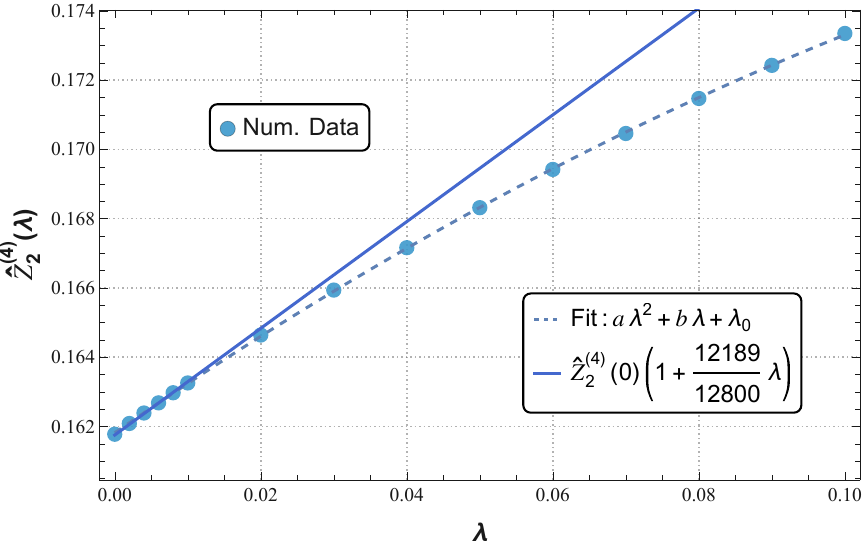} & 
        \includegraphics[width=0.45\textwidth]{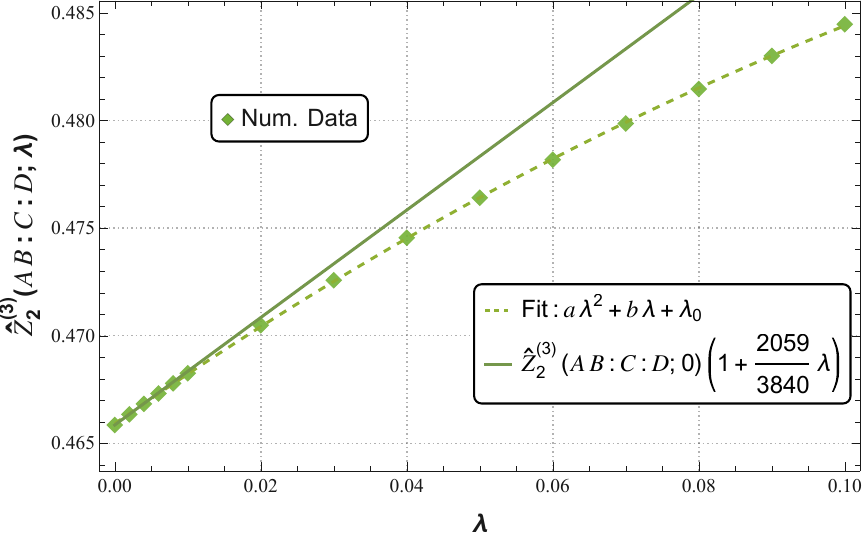} \\
      \includegraphics[width=0.45\textwidth]{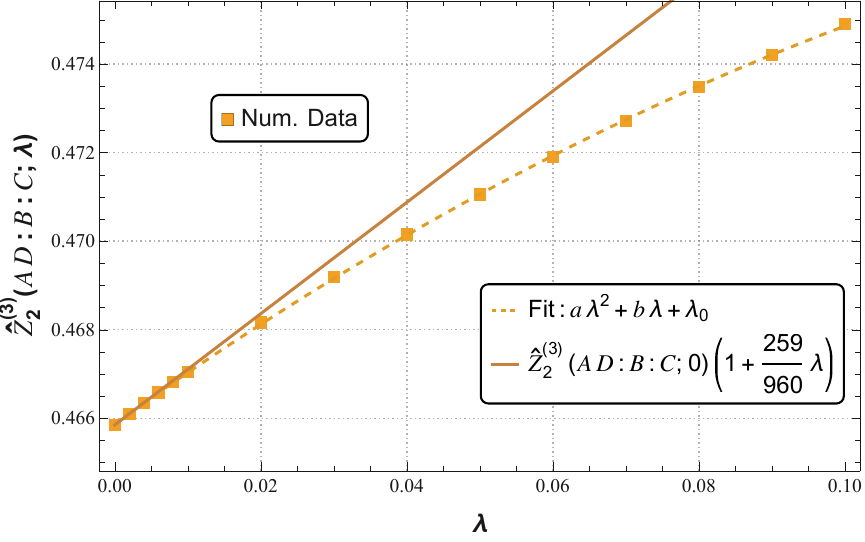}& 
        \includegraphics[width=0.45\textwidth]{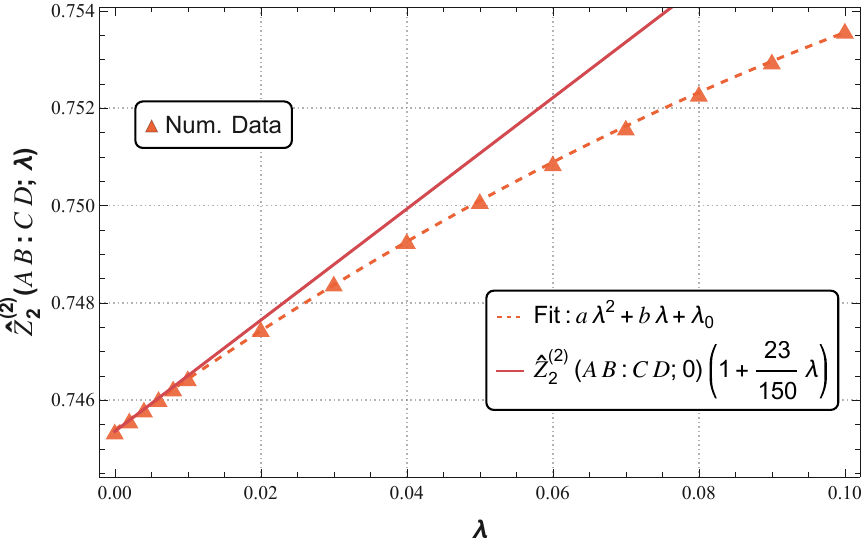}  \\
        \includegraphics[width=0.45\textwidth]{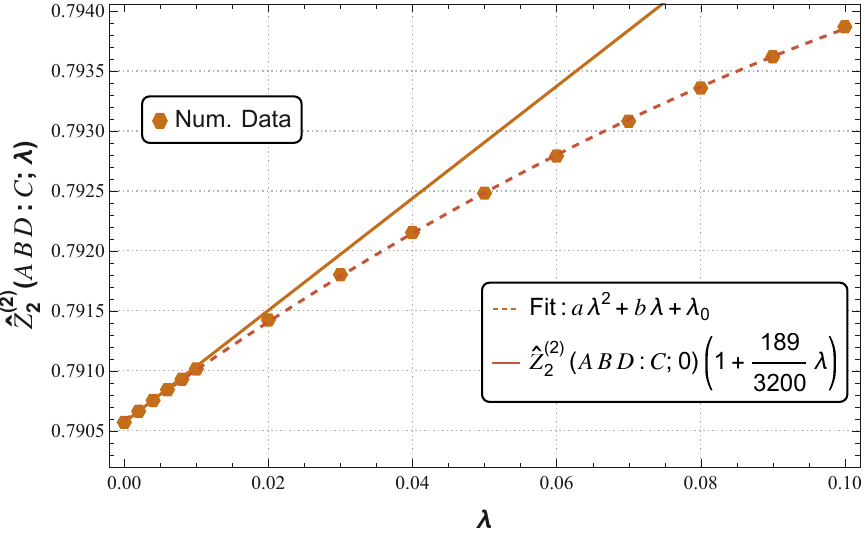}& 
        \includegraphics[width=0.45\textwidth]{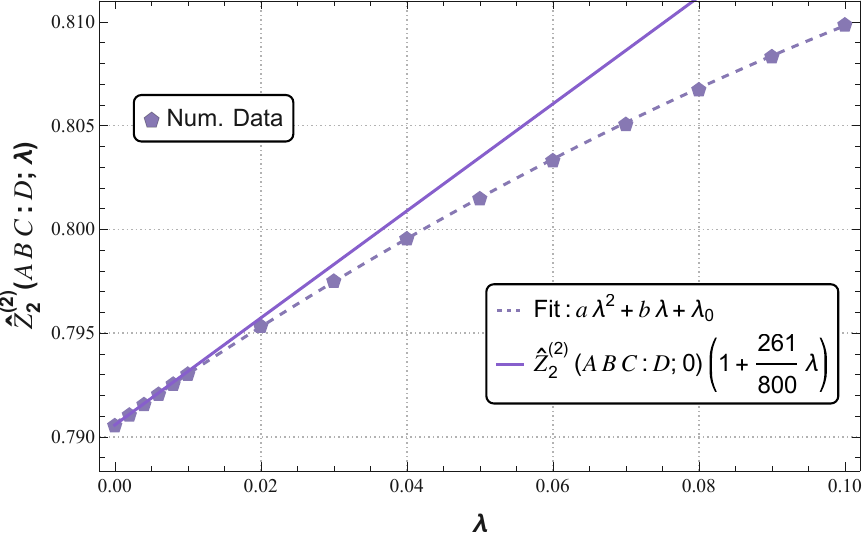}  \\
    \end{tabular}
     \caption{Numerical plots of $\zhat_2^{(\tilde{\q})}(\lambda)$ for the perturbed Gaussian state with $\mathtt{q}=4$ and $N_{A}=N_{B}=N_{C}=N_{D}=1$~\eqref{eq:PerturbedGaussianq4}.}
\label{fig:Pertq4Zqn}
\end{figure}

Similarly to the numerical study for $\text{GM}_2^{(3)}(\lambda)$, we examine the first-order approximation of the previous section for $\text{GM}_2^{(4)}(a=1/12;\lambda)$ for the perturbed Gaussian state defined by~\eqref{eq:PerturbedGaussianq4}. We also perform the corresponding Gaussian integrals over the degrees of freedom of the unperturbed subsystems $A,B,C$ before performing the numerical integrals only over the subsystem $D$. Figure~\ref{fig:Pertq4Zqn} displays the comparison between the numerical values of the perturbed replica partition functions $\zhat_2^{(\tilde{\mathtt{q}})}(\lambda)$, a quadratic fit of such results, and the first-order results~\eqref{eq:PertNZGMq4}-\eqref{eq:PertNZGMq4final}

The quadratic numerical fits of the results are given by
\begin{align}\label{eq:Pertq4NZGMNum}
 \zhat_2^{(4)}(\lambda)^{\mathrm{n.\,fit}}&=- 
 0.3047 \lambda^2+  
 0.1454 \lambda+0.1618 ,\\
    \zhat_2^{(3)}(AB:C:D;\lambda)^{\mathrm{n.\,fit}}&=- 0.5053 \lambda^2+0.2355 \lambda+0.4659 ,\\
    \zhat_2^{(3)}(AD:B:C;\lambda)^{\mathrm{n.\,fit}}&=- 
 0.2751 \lambda^2+ 0.1172 \lambda + 0.4659,\\
  \zhat_2^{(2)}(AB:CD;\lambda)^{\mathrm{n.\,fit}}&=- 
 0.2500 \lambda^2+ 0.1066 \lambda + 0.7454,\\
      \zhat_2^{(2)}(ABD:C;\lambda)^{\mathrm{n.\,fit}}&=- 
 0.1062 \lambda^2+ 0.0433 \lambda + 0.7906,\\
    \zhat_2^{(2)}(ABC:D;\lambda)^{\mathrm{n.\,fit}}&=- 
 0.5174 \lambda^2 + 0.2435 \lambda+ 0.7906~.
\end{align}
with $\zhat_2^{(3)}(AB:C:D;\lambda)^{\mathrm{n.\,fit}}=\zhat_2^{(3)}(AC:B:D;\lambda)^{\mathrm{n.\,fit}}=\zhat_2^{(3)}(BC:A:D;\lambda)^{\mathrm{n.\,fit}}$, $\zhat_2^{(3)}(AD:B:C;\lambda)^{\mathrm{n.\,fit}}=\zhat_2^{(3)}(BD:A:C;\lambda)^{\mathrm{n.\,fit}}=\zhat_2^{(3)}(CD:A:B;\lambda)^{\mathrm{n.\,fit}}$, $ \zhat_2^{(2)}(AB:CD;\lambda)^{\mathrm{n.\,fit}}=\zhat_2^{(2)}(AC:BD;\lambda)^{\mathrm{n.\,fit}}=\zhat_2^{(2)}(AD:BC;\lambda)^{\mathrm{n.\,fit}}$ and $ \zhat_2^{(2)}(ABD:C;\lambda)^{\mathrm{n.\,fit}}=\zhat_2^{(2)}(ACD:B;\lambda)^{\mathrm{n.\,fit}}=\zhat_2^{(2)}(BCD:A;\lambda)^{\mathrm{n.\,fit}}$.

Similarly to the $\mathtt{q}=3$ results, Fig.~\ref{fig:Pertq4Zqn} shows that the first-order perturbations~\eqref{eq:PertNZGMq4}-\eqref{eq:PertNZGMq4final} are a good approximation of the numerical results for a range $0\leq \lambda \lesssim 1/100$. Note that the coefficient of linear-order result for $\textrm{GM}^{(4)}_{2}(a=1/12;\lambda)$ given by~\eqref{eq:PertLinGMq4n2} is $113/153600\approx 7\times 10^{-4}$, which arises from substantial cancellations among the individual contributions from the replica partition functions. Consequently, the numerical evaluation of $\GM^{(4)}_2$ is highly sensitive to small inaccuracies in $\zhat^{\tilde{\mathtt{q}}}_{2}$. Indeed, numerical fits of the evaluation of the numerical replica partition functions into $\GM^{(4)}_2$ are dominated by the accumulated numerical noise of the numerical values of $\zhat^{\tilde{\mathtt{q}}}_{2}$.  Resolving the linear coefficient of the perturbed genuine multi-entropy~\eqref{eq:PertLinGMq4n2} and distinguishing it from the quadratic contribution~\eqref{eq:GMq4n2LambdaSq} require a numerical evaluation of the $\zhat^{\tilde{\mathtt{q}}}_{2}$ with a relative error lower than $10^{-7}$ and $10^{-9}$ respectively. Specifically, the numerical bottleneck is the computation of $\zhat^{(4)}_{2}(\lambda)$, which involves an $8$-dimensional integral over the degrees of freedom of subsystem $D$. All other $\zhat^{\tilde{\mathtt{q}}}_{2}$ can be evaluated numerically with significantly higher accuracy. For instance, numerically computing $\zhat^{(4)}_{2}(\lambda_{}=0)$ with an error estimate of $10^{-2}$ leads to a difference of $4\times 10^{-6}$ with respect to the exact unperturbed $\GM^{(4)}_2(a=1/12;0)$.\footnote{For the numerical integration, we used NIntegrate with MaxErrorIncreases $=500000$ in Mathematica.} Extrapolating this difference to $\lambda \in (0,1/500]$ implies that the error estimate in the numerical integration is too large to resolve the linear behavior of~\eqref{eq:PertLinGMq4n2}.We provide a more detailed analysis of the numerical error propagation that enters the genuine multi-entropy in Appendix~\ref{app:NumPerturb}. 
As a result, in order to resolve the analytic coefficient from direct numerical fits of $\GM^{(4)}_2$, we need to perform the numerical integration with even higher numerical precision. 
Since such a verification would require computationally intensive
high-precision numerical integration, we restrict the numerical
comparison to the individual replica partition functions and
do not pursue it here.

\section{Comparison with stabilizer states}
\label{sec:stabilizer}

At $n=2$, the relation $\GM_2^{(4)}(1/3)=-I_{3,2}/4$ was observed numerically
for random qubit graph states in Ref.~\cite{Iizuka:2025pqq}.
For general $\q$, the factorization in Eq.~\eqref{eq:bipsum} was proposed
as a consequence of the conjectured Coxeter formula in
Ref.~\cite{Akella:2026xza}. That work establishes the factorization
for $\q=2,3$, but does not prove it for general $\q$.
If this factorization holds, the analysis of Sec.~\ref{sec:n2} implies
Eq.~\eqref{eq:n2result} for stabilizer states as well: GM vanishes for
odd $\q$ and is proportional to the $(\q-1)$-partite information for
even $\q$, consistently with the four-party numerical observation above. The Gaussian derivation of the
factorization uses the two sign characters of $\Z_2$. For qubit graph states the
quadratic form lives over $\mathbb F_2$, where $-1=+1$, so that particular character
decomposition does not directly establish the stabilizer factorization.

At $\q=4$, $n=3$, the coefficient $1/9$ in Eq.~\eqref{eq:q4n3} agrees with the
toric-code calculations and numerical tests of random graph states in
Ref.~\cite{Akella:2026rbe}. This comparison concerns the stabilizer states and
partitions investigated there. Our Gaussian identity holds for every finite-mode pure
bosonic Gaussian state and does not assume permutation symmetry.

An exact comparison is provided by the Abelian Chern--Simons key-ring link states studied in Ref.~\cite{Chang:2026uds}. Remarkably, the unified Gaussian identities in Eqs.~\eqref{eq:q4n3} and \eqref{eq:q5} coincide with the key-ring identities derived in Eqs.~(3.65) and (3.77) of that reference, in the same conventions for $a$ and $b$. For key-ring states, these identities hold for every integer $n\ge2$, whereas for arbitrary finite-mode pure bosonic Gaussian states we have established them for $2\le n<\q$. Appendix~\ref{app:GHZ} explains this agreement: local unitaries decompose key-ring states into GHZ factors, and spectator cancellation in GM leaves only the factors involving all parties, giving the all-$n$ identities.

The four-party Gaussian identity at $n=3$ does not extend to all qudit stabilizer
states. For the $k=3$ link state with
\[
 (L_{KT_1},L_{KT_2},L_{KT_3},L_{T_1T_2},L_{T_1T_3},L_{T_2T_3})=(1,1,0,0,1,2),
\]
Table~7 of Ref.~\cite{Chang:2026uds} reports
$\GM_3^{(4)}(0)=-\frac49\log3$ and $I_{3,3}=-2\log3$. Thus, for every $a$,
\begin{equation}
 \GM_3^{(4)}(a)-\left(\frac19-a\right)I_{3,3}
 =-\frac29\log3\ne0.
 \label{eq:qutrit-deviation}
\end{equation}
Could a different choice of coefficients reproduce the GM of every
four-party qutrit stabilizer state using only bipartition entropies?
Consider first $a=0$. Let $U=S_3^{(2)}[3:1]$ be the sum over the four
one-versus-three cuts and $V=S_3^{(2)}[2:2]$ the sum over the three
two-versus-two cuts. A formula valid for every such state also holds
after any relabelling of the parties. Averaging over all relabellings
leaves GM unchanged and gives every cut of the same type the same
coefficient. It therefore suffices to consider
$\GM_3^{(4)}(0)=\alpha U+\beta V$.

Two states fix both coefficients. For a qutrit Bell pair with two pure
spectators, GM vanishes and $U=V=2\log 3$. Hence $\beta=-\alpha$, so
the formula must be proportional to $U-V=I_{3,3}$. For the four-party
qutrit GHZ state, $I_{3,3}=\log 3$ and $\GM_3^{(4)}(0)=\tfrac19\log 3$,
which fixes $\alpha=1/9$. For the link state above, this unique candidate
predicts $\GM_3^{(4)}(0)=\tfrac19 I_{3,3}=-\tfrac29\log 3$, whereas
the actual value is $-\tfrac49\log 3$.
Changing $a$ cannot restore a universal linear formula since 
$\GM_3^{(4)}(a)=\GM_3^{(4)}(0)-aI_{3,3}$. Over $\mathbb F_3$, $x^3-1=(x-1)^3$, so the
Gaussian decomposition into three distinct replica phases is unavailable for this
qutrit calculation.

At $n=4$, there is a direct obstruction to transferring the Gaussian Fourier proof
to qubits. Over $\mathbb F_2$, $x^4-1=(x-1)^4$, so the cyclic replica shift of order
four does not split into four distinct characters, even after extending the field.
The Gaussian decomposition into four replica phases therefore cannot be applied in
the same way. This observation alone does not determine whether qubit stabilizer GM
collapses at $\q=5$, $n=4$. Equations~\eqref{eq:q5} and \eqref{eq:q5n4K} establish
the Gaussian reduction independently of that question. The $n=2$ comparison also
shows that the absence of the Gaussian character decomposition does not by itself
preclude a collapse identity.

\section{Discussion}
\label{sec:discussion}

For pure bosonic Gaussian states with finitely many modes, the reduction of integer R\'enyi GM to lower-party multi-entropies is governed by a simple count. The $n$th replica contraction sees at most $n$ distinct phases, and merging parties that share a phase leaves the determinant of that Fourier sector unchanged. When $n\le\q-2$, the $\q$-partite multi-entropy is therefore fixed by data on at most $n$ parties, and when $n=\q-1$ the only new sectors are cancelled one by one by the genuine subtraction. GM at $n<\q$ is accordingly a combination of multi-entropies with at most $\q-2$ parties. At $n=2$ the result reduces to a single number times the $(\q-1)$-partite information for even $\q$, and to zero for odd $\q$. For four and five parties the remaining data at $n=\q-2$ and $n=\q-1$ is a single combination, $I_{3,n}$ or $\partial_b\GM_n^{(5)}$, multiplied by a factor that vanishes at a definite value of the free parameter.

This collapse identifies the entropic data needed to evaluate GM. For Gaussian states of free bosonic lattice models, GM at $n<\q$ can be reconstructed as a state-independent linear combination of multi-entropies involving fewer parties. These lower-party quantities can themselves diagnose genuine $\q$-partite entanglement of the original state. In particular, for pure four-party states a nonzero $I_{3,n}$ certifies genuine four-party entanglement, even though it is constructed entirely from bipartition entropies. The four-party collapse therefore allows GM to be evaluated without independently computing the four-party multi-entropy, while retaining its role as a diagnostic of genuine four-party entanglement. Conversely, these identities provide a natural baseline beyond the Gaussian class: a nonzero $\GM_2^{(4)}(a=1/12)$, for instance, implies that the entropies cannot be those of any pure bosonic Gaussian state.

The same reasoning applies to three parties. Since multi-entropies are invariant under unitaries acting within each party, a nonzero $\GM_2^{(3)}$ or $\GM_2^{(4)}(a=1/12)$ excludes local-unitary equivalence to a pure bosonic Gaussian state. In qubit systems, $\GM_2^{(3)}$ also vanishes for all stabilizer states. This follows from their decomposition into GHZ states, Bell pairs and product states under local Clifford unitaries~\cite{Bravyi:2005ztn}, together with additivity and the vanishing of $\GM_2^{(3)}$ for each factor~\cite{Iizuka:2025ioc}, or equivalently from the $\q=3$ factorization~\cite{Akella:2026xza}. A nonzero $\GM_2^{(3)}$ therefore witnesses nonlocal magic~\cite{Cao:2023mzo,Cao:2024nrx}: no unitaries acting within the three parties can map the state to a stabilizer state. This is a sufficient diagnostic, not a measure of nonlocal magic; its vanishing does not imply the absence of nonlocal magic. For four parties, Ref.~\cite{Iizuka:2025pqq} first identified the relation $\GM_2^{(4)}(a=1/3)=-I_{3,2}/4$ in graph states, equivalently $\GM_2^{(4)}(a=1/12)=0$. This relation received further numerical support in Ref.~\cite{Akella:2026rbe}. Assuming its validity for all qubit stabilizer states, a nonzero $\GM_2^{(4)}(a=1/12)$ also witnesses nonlocal magic.

For three parties, $\GM_2^{(3)}$ equals one half of the $(m,n)=(2,2)$ R\'enyi Markov gap~\cite{Iizuka:2025ioc}. Its interpretation as a witness of nonlocal magic applies to the Haar-random model of an evaporating black hole when the subsystems are built from qubits. In this model, the multi-entropy curve was compared with the R\'enyi reflected entropy and R\'enyi negativity curves in Ref.~\cite{Iizuka:2024pzm}. The $\GM_2^{(3)}$ curve for the black hole and two radiation subsystems was subsequently computed in Ref.~\cite{Iizuka:2025ioc}, where it was found to become large only after the Page time. Within the same large-dimension approximation, this result can thus be interpreted as the post-Page growth of a witness of nonlocal magic for that tripartition. Suppression of this witness before the Page time does not establish the absence of nonlocal magic\footnote{Note added: Recently a spectral characterization of tripartite nonlocal magic was given in Ref.~\cite{Akella:2026dje}.}.

At $n=2$, the conjectured bipartition factorization would imply the same GM identities for stabilizer states. At $\q=4$, $n=3$, the Gaussian coefficient agrees with the toric-code and random-graph examples discussed in Sec.~\ref{sec:stabilizer}. The key-ring link-state identities also have the same coefficients at the corresponding low indices, whereas the qutrit example in Eq.~\eqref{eq:qutrit-deviation}  rules out the only state-independent linear combination of bipartition
entropies compatible with both the Bell-pair and GHZ examples. These comparisons distinguish agreement within specific stabilizer families from an identity valid throughout the Gaussian class.

Several questions remain. All statements here concern integer $n\ge2$ and finitely many modes. Whether the low-index collapse survives analytic continuation to $n=1$
remains open. In field theory, Eq.~\eqref{eq:general} applies with common UV and IR regulators, and the continuum behavior, for example the logarithmic term where three regions meet in a $2+1$-dimensional free scalar, remains to be determined. For fermionic Gaussian states, an analogous determinant formula exists, but the merging property must be reexamined because reduced states of disconnected regions carry Jordan--Wigner strings. Finally, it would be interesting to determine which parts of the phase-sector argument extend to qudit stabilizer states, and how the field characteristic enters such a construction.
\newenvironment{acknowledgments}{\section*{Acknowledgments}}{}
\begin{acknowledgments}
H.A.C.~was supported by the National Science and Technology Council, the Ministry of Education (Higher Education Sprout Project NTU-114L104022-1), and the National Center for Theoretical Sciences of Taiwan. 
N.I.~was supported in part by NSTC of Taiwan Grant Number
114-2112-M-007-025-MY3, and by MEXT KAKENHI Grant-in-Aid for
Transformative Research Areas A ``Extreme Universe'' No.~21H05184. M.N.~was supported by JSPS KAKENHI Grant No.~JP25K23430.
We used GPT-6 Astra (OpenAI) and Claude Opus 5.5 (Anthropic) to assist with the development and examination of mathematical arguments, numerical computations, and manuscript preparation. All results were checked by the authors, who take full responsibility for the content of this
paper.
\end{acknowledgments}

\appendix

\section{An explicit example of the determinant formula: three parties at $n=2$}
\label{app:example}

We work out the replica contraction from its definition for $\q=3$, $n=2$, with one mode
in each of the parties $A$, $B$, $C$. There are $m=n^{\q-1}=4$ replicas, labelled by
$\br=(r_1,r_2)\in\Z_2^2$, and the replica directions are $e_A=(1,0)$, $e_B=(0,1)$ and
$e_C=(0,0)$. We denote the ket coordinates in replica $\br$ by
$x(\br)=(a_{\br},b_{\br},c_{\br})$ and order the twelve real integration variables
replica by replica,
\begin{equation}
 \mathbf x=\bigl(\,\underbrace{a_{00},b_{00},c_{00}}_{(0,0)},\;
 \underbrace{a_{10},b_{10},c_{10}}_{(1,0)},\;
 \underbrace{a_{01},b_{01},c_{01}}_{(0,1)},\;
 \underbrace{a_{11},b_{11},c_{11}}_{(1,1)}\,\bigr)^T .
\end{equation}
With $P_A=\mathrm{diag}(1,0,0)$, $P_B=\mathrm{diag}(0,1,0)$ and $P_C=\mathrm{diag}(0,0,1)$
projecting onto one party, the permutation $T$ of Sec.~\ref{sec:fourier} is the
$12\times12$ matrix
\begin{equation}\label{eq:Tq3n2}
 T=\begin{pmatrix}
 P_C & P_A & P_B & 0\\
 P_A & P_C & 0 & P_B\\
 P_B & 0 & P_C & P_A\\
 0 & P_B & P_A & P_C
 \end{pmatrix},
\end{equation}
written in $3\times3$ blocks with rows and columns ordered as $(0,0),(1,0),(0,1),(1,1)$.
Each block row takes $A$ from the replica shifted by $e_A$, $B$ from the replica shifted
by $e_B$, and $C$ from the same replica, so that
\begin{equation}
 T\mathbf x=\bigl(\,a_{10},b_{01},c_{00},\;
 a_{00},b_{11},c_{10},\;
 a_{11},b_{00},c_{01},\;
 a_{01},b_{10},c_{11}\,\bigr)^T
\end{equation}
lists the bra coordinates of the four replicas.
 No new variables are introduced on the bra
side: the coordinate $a_{10}$ in the bra of replica $(0,0)$ is the same variable as in
the ket of replica $(1,0)$. The contraction is therefore
\begin{equation}
\begin{aligned}
 \zhat_2^{(3)}=\int\prod_{\br}da_{\br}\,db_{\br}\,dc_{\br}\;
 &\psi(a_{00},b_{00},c_{00})\,\psi(a_{10},b_{10},c_{10})\,
 \psi(a_{01},b_{01},c_{01})\,\psi(a_{11},b_{11},c_{11})\\
 \times\;&\overline{\psi(a_{10},b_{01},c_{00})}\,\overline{\psi(a_{00},b_{11},c_{10})}\,
 \overline{\psi(a_{11},b_{00},c_{01})}\,\overline{\psi(a_{01},b_{10},c_{11})} ,
\end{aligned}
\label{eq:app-Z23}
\end{equation}
which holds for any pure state of three modes.
For the Gaussian state~\eqref{eq:state}, the integrand is
$(\det R/\pi^3)^2e^{-\mathbf x^T\mathcal A\mathbf x}$ with the $12\times12$ kernel of
Eq.~\eqref{eq:bigdet}.

At $n=2$, the Fourier transform $\tilde a_{\bk}=\frac12\sum_{\br}(-1)^{\bk\cdot\br}a_{\br}$, and likewise for $b$ and $c$, is a real orthogonal change of variables that simultaneously diagonalizes the replica translations. In the original variables, $T$ permutes coordinates among the four replicas. In the Fourier variables, its action becomes
\begin{equation}
 \begin{pmatrix}
 \tilde a_{\bk}\\
 \tilde b_{\bk}\\
 \tilde c_{\bk}
 \end{pmatrix}
 \longmapsto
 \underbrace{\begin{pmatrix}
 (-1)^{k_1}&0&0\\
 0&(-1)^{k_2}&0\\
 0&0&1
 \end{pmatrix}}_{D_{\bk}}
 \begin{pmatrix}
 \tilde a_{\bk}\\
 \tilde b_{\bk}\\
 \tilde c_{\bk}
 \end{pmatrix}.
\end{equation}
Thus $D_{\bk}$ records the sign by which $T$ multiplies each party's Fourier variable in the sector $\bk$. For example, $D_{(1,0)}=\mathrm{diag}(-1,1,1)$ reverses the sign of $\tilde a_{(1,0)}$ while leaving $\tilde b_{(1,0)}$ and $\tilde c_{(1,0)}$ unchanged.

The transformation matrix can be written explicitly. Ordering both the replica labels $\br$ and the Fourier labels $\bk$ as $(0,0),(1,0),(0,1),(1,1)$, define
\begin{equation}
 F=\frac12
 \begin{pmatrix}
 1&1&1&1\\
 1&-1&1&-1\\
 1&1&-1&-1\\
 1&-1&-1&1
 \end{pmatrix},
 \qquad F^TF=I_4.
\end{equation}
The same matrix acts on the replica coordinates of each party. In the replica-by-replica ordering of $\mathbf x$ used above, the full $12\times12$ transformation is therefore
\begin{equation}
 \mathcal F=F\otimes I_3,
 \qquad
 \tilde{\mathbf x}=\mathcal F^T\mathbf x,
\end{equation}
where $\tilde{\mathbf x}$ is ordered as $(\tilde a_{00},\tilde b_{00},\tilde c_{00},\tilde a_{10},\ldots,\tilde c_{11})^T$. It diagonalizes $T$ as
\begin{equation}
 \mathcal F^TT\mathcal F
 =D_{(0,0)}\oplus D_{(1,0)}\oplus D_{(0,1)}\oplus D_{(1,1)}.
\end{equation}
Since $\mathcal F$ acts only on the replica labels, it leaves $I_4\otimes W$ and $I_4\otimes\overline W$ unchanged. The Gaussian kernel consequently becomes
\begin{equation}
 \mathcal F^T\mathcal A\mathcal F
 =\begin{pmatrix}
 R&0&0&0\\
 0&M_{(1,0)}&0&0\\
 0&0&M_{(0,1)}&0\\
 0&0&0&M_{(1,1)}
 \end{pmatrix},
 \qquad
 M_{\bk}=\frac12\left(W+D_{\bk}^T\overline W D_{\bk}\right).
\end{equation}
Since $D_{\bk}$ is real, $D_{\bk}^T=D_{\bk}^\dagger$, and these blocks coincide with
those of Eq.~\eqref{eq:blocks}.
This explicitly exhibits the four $3\times3$ blocks of the original $12\times12$ kernel.
Accordingly, the integral factorizes into four three-dimensional Gaussian integrals, reproducing Eq.~\eqref{eq:general}.

To see the entries of each block explicitly, write $D_{\bk}=\mathrm{diag}(s_A,s_B,s_C)$, where each $s_i=\pm1$. Multiplication by $D_{\bk}^T$ on the left and $D_{\bk}$ on the right multiplies the $ij$ entry of $\overline W$ by the product of the two signs:
\begin{equation}
 \left(D_{\bk}^T\overline W D_{\bk}\right)_{ij}
 =s_i s_j\,\overline W_{ij}.
\end{equation}
Using $W_{ij}=R_{ij}+iJ_{ij}$, the corresponding entry of $M_{\bk}$ is therefore
\begin{equation}
 (M_{\bk})_{ij}
 =\frac12\left[(R_{ij}+iJ_{ij})+s_i s_j(R_{ij}-iJ_{ij})\right].
\end{equation}
If $i$ and $j$ carry the same sign, then $s_i s_j=+1$: the imaginary parts cancel, leaving $R_{ij}$. If they carry opposite signs, then $s_i s_j=-1$: the real parts cancel, leaving $iJ_{ij}$. Thus
\begin{equation}
 (M_{\bk})_{ij}=\begin{cases}
 R_{ij}, & \text{$i,j$ carry the same sign},\\
 iJ_{ij}, & \text{$i,j$ carry opposite signs}.
 \end{cases}
\end{equation}
For example, in the sector $\bk=(1,0)$, the signs on $(A,B,C)$ are $(-1,+1,+1)$. With mode indices $1,2,3$ corresponding to $A,B,C$, respectively, the block is
\begin{equation}
 M_{(1,0)}=
 \begin{pmatrix}
 R_{11}&iJ_{12}&iJ_{13}\\
 iJ_{12}&R_{22}&R_{23}\\
 iJ_{13}&R_{23}&R_{33}
 \end{pmatrix}.
\end{equation}
The entries connecting $A$ to $B$ or $C$ retain only $iJ$, while those within the same-sign group $BC$ retain only $R$.
Its determinant is
\begin{equation}
 \det M_{(1,0)}
 =R_{11}(R_{22}R_{33}-R_{23}^2)
 +J_{12}^2R_{33}+J_{13}^2R_{22}
 -2J_{12}J_{13}R_{23}.
\end{equation}
Thus the off-diagonal phase parameters $J_{12}$ and $J_{13}$ contribute to the determinant. The diagonal phase parameters $J_{11},J_{22},J_{33}$ cancel already in the construction of every block, since $s_i^2=1$ gives $(M_{\bk})_{ii}=R_{ii}$, and therefore do not enter any of the determinants. The trivial character $\bk=(0,0)$ gives $M_{\bm0}=R$ and hence contributes the unit factor $\sqrt{\det R/\det M_{\bm0}}=1$ to $\zhat_2^{(3)}$. The three nontrivial characters $(1,0)$, $(0,1)$ and $(1,1)$ separate the parties as $A|BC$, $B|AC$ and $AB|C$, respectively. In the sector $(1,1)$, $A$ and $B$ carry the same sign, so merging them leaves the block unchanged; this is the simplest instance of the merging property of Sec.~\ref{sec:collapse}.

Each nontrivial block is that of the two-party contraction for the corresponding
bipartition, which gives $\Tr\rho_X^2=\sqrt{\det R/\det M_X}$. Hence
\begin{equation}
 \zhat_2^{(3)}=\Tr\rho_A^2\,\Tr\rho_B^2\,\Tr\rho_C^2,
 \qquad
 S_2^{(3)}=\tfrac12\bigl[S_2^{(2)}(A)+S_2^{(2)}(B)+S_2^{(2)}(C)\bigr],
\end{equation}
using $\Tr\rho_{AB}^2=\Tr\rho_C^2$. Since $S_2^{(2)}[2:1]=S_2^{(2)}(A)+S_2^{(2)}(B)+S_2^{(2)}(C)$, this gives
$\GM_2^{(3)}=0$, in agreement with Ref.~\cite{Camargo:2026xrd}; Sec.~\ref{sec:n2}
extends the factorization to arbitrary $\q$.

\section{Spectator cancellation and GM families}
\label{app:families}

Let $s$ be a pure spectator and $\mu$ a partition of the other $\q-1$ parties with at
least two blocks. The partitions of all $\q$ parties that reduce to $\mu$ are
$\mu\cup\{\{s\}\}$ and the $|\mu|$ partitions in which $s$ joins one block of $\mu$.
Spectator cancellation requires
\begin{equation}
 W_s(\mu)=c_{\mu\cup\{\{s\}\}}+\sum_{B\in\mu}c_{(\mu\setminus B)\cup\{B\cup s\}}=0
\end{equation}
for every such $\mu$. For $\q=5$ the conditions from $\mu$ of types $[1:1:1:1]$, $[2:1:1]$,
$[2:2]$ and $[3:1]$ are $1+4c_{[2:1:1:1]}=0$, $c_{[2:1:1:1]}+c_{[3:1:1]}+2c_{[2:2:1]}=0$,
$c_{[2:2:1]}+2c_{[3:2]}=0$ and $c_{[3:1:1]}+c_{[4:1]}+c_{[3:2]}=0$, which leave one free
parameter and give Eq.~\eqref{eq:GM5} with $b=c_{[4:1]}$. The combination
$\partial_b\GM_n^{(5)}$ of Eq.~\eqref{eq:dGM5} is the solution with
$c_{[1:1:1:1:1]}=c_{[2:1:1:1]}=0$, normalized by $c_{[4:1]}=1$.

\section{Key-ring states and GHZ factors}
\label{app:GHZ}

This appendix explains the all-$n$ collapse of key-ring states through a
local decomposition into GHZ factors, where their coefficients in the collapse agree with the coefficients in Eqs.~\eqref{eq:collapseGaussianq4} and \eqref{eq:collapseGaussianq5}.

\subsection{Local GHZ decomposition of key-ring states}
\label{app:GHZ-keyring}

Consider first a key-ring state with one component in each of the $\q$
parties. Denote the central component by $K$, the remaining components by
$T_2,\ldots,T_\q$, and their linking numbers with $K$ by $L_2,\ldots,L_\q$.
The normalized state is
\begin{equation}
 \lvert\psi_{\mathrm{KR}}\rangle
 =\frac{1}{k^{\q/2}}
 \sum_{x,y_2,\ldots,y_\q\in\Z_k}
 \exp\left(\frac{2\pi i}{k}x\sum_{a=2}^{\q}L_a y_a\right)
 \lvert x\rangle_K\bigotimes_{a=2}^{\q}\lvert y_a\rangle_{T_a}.
 \label{eq:app-keyring-state}
\end{equation}
Applying an inverse discrete Fourier transform to each leaf gives
\begin{equation}
 \lvert\psi_{\mathrm{KR}}\rangle
 \simeq
 \frac{1}{\sqrt{k}}\sum_{x\in\Z_k}
 \lvert x\rangle_K
 \bigotimes_{a=2}^{\q}\lvert L_a x\bmod k\rangle_{T_a},
 \label{eq:app-keyring-copy}
\end{equation}
where $\simeq$ denotes equivalence under unitaries acting separately
within each party.

If $k$ is prime and all $L_a$ are nonzero modulo $k$, the local
relabeling $L_a x\mapsto x$ turns Eq.~\eqref{eq:app-keyring-copy} into
a $\q$-party GHZ state. For composite $k$, some leaves retain only
part of the information in $x$. This gives GHZ factors on different
subsets of the parties, as follows.

Write
\begin{equation}
 k=\prod_{\ell\mid k}\ell^{r_\ell},
 \qquad
 v_{\ell a}=\min\{r_\ell,v_\ell(L_a)\},
 \label{eq:app-valuations}
\end{equation}
where $\ell$ runs over the prime divisors of $k$ and
$v_\ell(0)=+\infty$. The Chinese remainder theorem gives a local
basis identification
\[
 \lvert x\rangle
 \longleftrightarrow
 \bigotimes_{\ell\mid k}\lvert x\bmod\ell^{r_\ell}\rangle,
\]
under which Eq.~\eqref{eq:app-keyring-copy} factorizes over the prime
powers.

For a fixed prime power $\ell^r$, write
$L_a=\ell^{v_a}u_a$ modulo $\ell^r$, with $u_a$ a unit whenever
$v_a<r$. A local permutation removes $u_a$ from the leaf label.
Expanding the central variable as
\begin{equation}
 x=\sum_{s=0}^{r-1}\ell^s x_s,\qquad x_s\in\Z_\ell,
\end{equation}
the label $\ell^{v_a}x\bmod\ell^r$ retains precisely the digits
$x_s$ with $s<r-v_a$. Since the sum over $x$ is a product of uniform
sums over its digits, each digit produces a GHZ factor on
\begin{equation}
 \mathcal A_{\ell,s}
 =\{K\}\cup
 \{T_a:\ s<r_\ell-v_{\ell a}\}.
 \label{eq:app-GHZ-support}
\end{equation}
Thus
\begin{equation}
 \lvert\psi_{\mathrm{KR}}\rangle
 \simeq
 \bigotimes_{\ell\mid k}\ \bigotimes_{s=0}^{r_\ell-1}
 \lvert\mathrm{GHZ}_{\ell}\rangle_{\mathcal A_{\ell,s}}
 \otimes\lvert\mathrm{local}\rangle,
 \label{eq:app-GHZ-decomposition}
\end{equation}
where
\[
 \lvert\mathrm{GHZ}_{d}\rangle_{\mathcal A}
 =\frac{1}{\sqrt d}\sum_{z=0}^{d-1}
 \bigotimes_{A\in\mathcal A}\lvert z\rangle_A.
\]
A factor supported only on $K$ is a local pure state, and
$\lvert\mathrm{local}\rangle$ collects the fixed local digits.

For example, at $k=4$ with $(L_2,L_3,L_4)=(1,2,2)$, the digit
$x_0$ in $x=x_0+2x_1$ is shared by all four parties, whereas $x_1$
is shared only by $K$ and $T_2$. Up to local pure factors,
\begin{equation}
 \lvert\psi_{\mathrm{KR}}\rangle
 \simeq
 \lvert\mathrm{GHZ}_2\rangle_{KT_2T_3T_4}
 \otimes
 \lvert\mathrm{Bell}_2\rangle_{KT_2}.
\end{equation}

The decomposition also applies when several link components belong
to one party. Couplings between $K$ and leaves within the central
party can be removed by a unitary within that party. In a noncentral
party, repeated copies of the same digit can be removed by local
unitaries, leaving one copy of each available digit. The effective
valuation is therefore the minimum of the valuations of the links
entering that party. Equivalently, its effective linking number is
their greatest common divisor, as in
Ref.~\cite{Chang:2026uds}.

\subsection{The all-$n$ four- and five-party identities}
\label{app:GHZ-collapse}

Replica contractions factorize under tensor products, so multi-entropies
and GM are additive. A GHZ factor in
Eq.~\eqref{eq:app-GHZ-decomposition} that does not involve every party
makes no contribution to $\q$-party GM: at least one party is a pure
spectator for that factor. Consequently, only the GHZ factors shared
by all $\q$ parties survive.

Their total weight is
\begin{equation}
 H_{\mathrm{KR}}
 =\sum_{\ell\mid k}
 \left(r_\ell-\max_{a=2,\ldots,\q}v_{\ell a}\right)\log\ell
 =\log\frac{k}
 {\operatorname{lcm}_{a=2,\ldots,\q}\gcd(k,L_a)}.
 \label{eq:app-HKR}
\end{equation}
For grouped components, the $L_a$ in this expression are the
effective linking numbers described above.

For a $\tilde{\q}$-party GHZ state, $\tilde{\q}\ge2$, the replica contraction forces
the labels of all $n^{\tilde{\q}-1}$ copies to coincide. Hence
\begin{equation}
 \zhat_n^{(\tilde{\q})}(\mathrm{GHZ}_d)=d^{\,1-n^{\tilde{\q}-1}},
 \qquad
 S_n^{(\tilde{\q})}(\mathrm{GHZ}_d)
 =h_{\tilde{\q}}(n)\log d,
 \qquad
 h_{\tilde{\q}}(n)=\sum_{j=0}^{\tilde{\q}-2}\frac1{n^j}.
 \label{eq:app-GHZ-entropy}
\end{equation}
Grouping several parties of a GHZ state into one party gives the
same expression with the corresponding reduced party number.

For four parties, the tripartite information also vanishes on every
GHZ factor that omits a party, while a full four-party GHZ factor
contributes $\log d$. Therefore
\begin{equation}
 I_{3,n}=H_{\mathrm{KR}}.
\end{equation}
Using Eq.~\eqref{eq:GM4}, the contribution of a full GHZ factor is
\begin{equation}
 \GM_n^{(4)}(a;\mathrm{GHZ}_d)
 =\left[h_4(n)-2h_3(n)+\frac43-a\right]\log d
 =\left(\frac{n^2-3n+3}{3n^2}-a\right)\log d.
\end{equation}
Adding the surviving factors gives
\begin{equation}
 \boxed{
 \GM_n^{(4)}(a)
 =\left(\frac{n^2-3n+3}{3n^2}-a\right)I_{3,n},
 \qquad n\ge2.
 }
 \label{eq:app-keyring-four}
\end{equation}

For five parties, $\partial_b\GM_n^{(5)}$ likewise vanishes on
factors with a pure spectator, since $\GM_n^{(5)}(b)$ does so for
every $b$. The multiplicities of the partition types in
Eqs.~\eqref{eq:GM5} and \eqref{eq:dGM5} give
\begin{align}
 \partial_b\GM_n^{(5)}(\mathrm{GHZ}_d)
 &=\left[-2h_3(n)+3\right]\log d
 =\frac{n-2}{n}\log d,
 \\
 \GM_n^{(5)}(0;\mathrm{GHZ}_d)
 &=\left[h_5(n)-\frac52h_4(n)+2h_3(n)-\frac12\right]\log d
 =\frac{(n-1)(n-2)}{2n^3}\log d.
\end{align}
Thus
\begin{equation}
 \partial_b\GM_n^{(5)}=\frac{n-2}{n}H_{\mathrm{KR}},
 \qquad
 \GM_n^{(5)}(0)=\frac{(n-1)(n-2)}{2n^3}H_{\mathrm{KR}},
\end{equation}
and
\begin{equation}
 \boxed{
 \GM_n^{(5)}(b)
 =\left(b+\frac{n-1}{2n^2}\right)\partial_b\GM_n^{(5)},
 \qquad n\ge2.
 }
 \label{eq:app-keyring-five}
\end{equation}
At $n=2$, both sides vanish identically.

Equations~\eqref{eq:app-keyring-four} and
\eqref{eq:app-keyring-five} reproduce the all-$n$ identities of
Ref.~\cite{Chang:2026uds}. Their origin is the GHZ
factorization of the key-ring state together with spectator
cancellation. The state can contain additional entanglement in
GHZ factors supported on fewer parties, but $\q$-party GM retains
only the quantity $H_{\mathrm{KR}}$.

\section{Numerical check of the collapse without Fourier diagonalization}\label{app:NumericalCheck}
As a cross check of the collapse, we have numerically confirmed the collapse without Fourier diagonalization. Instead of using the Fourier determinant formula \eqref{eq:general}, we explicitly construct the matrix $\mathcal{A}$ \eqref{eq:matrixA} and evaluate the replica partition function $\zhat_n^{(\q)}$ \eqref{eq:bigdet} and the multi-entropy $S_n^{(\tilde{\q})}$ \eqref{eq:normalization}.
To construct $\mathcal{A}$, we need to construct the permutation matrix $T$ such as Eq.~\eqref{eq:Tq3n2}. For instance, $T$ for $\q=4,n=3,N_A=N_B=N_C=N_D=1$ can be constructed as follows.
\begin{align}\label{eq:Tq4n3}
    T&=I_3\otimes I_3\otimes S_3\otimes P_A+I_3\otimes S_3\otimes I_3\otimes P_B+S_3\otimes I_3\otimes I_3\otimes P_C+I_3\otimes I_3\otimes I_3\otimes P_D,\\
    S_3&=\begin{pmatrix}
    0 & 1 & 0 \\
    0 & 0 & 1 \\
    1 & 0 & 0 
    \end{pmatrix},\\
    P_A&=\mathrm{diag}(1,0,0,0), \, \,P_B=\mathrm{diag}(0,1,0,0), \,\, P_C=\mathrm{diag}(0,0,1,0), \,\, P_D=\mathrm{diag}(0,0,0,1).
\end{align}
For general $\q,n,N$, one can construct $T$ as a generalization of the direct product in Eq.~\eqref{eq:Tq4n3}.

We have randomly chosen components of $W$ to explicitly construct $\mathcal{A}$ for small $N$ cases and numerically calculated $\det \mathcal{A}$. Based on the obtained numerical values, we have verified that the collapse relations \eqref{eq:collapseGaussianq4} and \eqref{eq:collapseGaussianq5} hold true within the range of machine precision.

\subsection{Numerical check of the collapse for $\q=4$}

Let us show numerical examples. For $\q=4, N_A=N_B=N_C=N_D=1$, we choose
\begin{align}\label{Wq4}
{\tiny
   W= 
\begin{pmatrix}
 7.30877\, +1.13201 i & -5.19042+0.340329 i & 1.91241\, -0.414975 i & -0.578662-0.574207
   i \\
 -5.19042+0.340329 i & 5.94291\, -0.991292 i & -2.60291-0.00181358 i & 1.25471\, +0.57759
   i \\
 1.91241\, -0.414975 i & -2.60291-0.00181358 i & 3.75881\, -1.04559 i &
   -0.890926-0.728423 i \\
 -0.578662-0.574207 i & 1.25471\, +0.57759 i & -0.890926-0.728423 i & 3.43931\, -1.908 i
\end{pmatrix}.
}
\end{align}
The numerical values of the multi-entropy calculated from $W$ \eqref{Wq4} are shown in Table \ref{table:GMq4}, which satisfy the collapse relation \eqref{eq:collapseGaussianq4} at $n=2,3$, but the collapse relation does not hold true at $n=4$.

\begin{table}[h]
\centering
\begin{tabular}{|c|c|c|c|} \hline
    & $n=2$ & $n=3$ & $n=4$ \\ \hline
   $S_n^{(4)}[1:1:1:1]$ & $0.729699585$ &$0.584950123$ &$0.524372817$ \\ \hline
$S_n^{(3)}[2:1:1]$ & $3.649930142$ &$2.962321664$ & $2.662689799$ \\ \hline
$S_n^{(2)}[2:2]$ & $1.456534738$ &$1.204948667$ & $1.088118933$ \\ \hline
$S_n^{(2)}[3:1]$ & $1.462263602$ &$1.208732607$ & $1.091295116$ \\ \hline
$\GM_n^{(4)}(0)$ & $0.000477405$ &$0.000420438$ & $0.000574589$ \\ \hline
$\frac{n^2-3n+3}{3n^2}I_{3,n}$ &  $0.000477405$ &$0.000420438$ & $0.000463193$ \\ \hline
 \end{tabular}
 \caption{Numerical values of the multi-entropy computed from $W$ \eqref{Wq4}, which satisfy the collapse relation \eqref{eq:collapseGaussianq4} at $n=2,3$, but the collapse relation does not hold true at $n=4$.}
\label{table:GMq4}
 \end{table}

\subsection{Numerical check of the collapse for $\q=5$}

As another example, we choose
\begin{align}\label{Wq5}
{\tiny
   W= 
\begin{pmatrix}
 12.1185\, +0.690821 i & -3.98283-0.748627 i & 0.716944\, -1.05373 i & 3.7622\, +0.405567
   i & 2.46361\, -0.150882 i \\
 -3.98283-0.748627 i & 5.13006\, -0.91243 i & 1.0741\, -0.402053 i & -0.928921-0.808685 i
   & -4.19001-0.416848 i \\
 0.716944\, -1.05373 i & 1.0741\, -0.402053 i & 10.4528\, +0.636007 i & -3.91778+0.204776
   i & 3.20716\, -0.601795 i \\
 3.7622\, +0.405567 i & -0.928921-0.808685 i & -3.91778+0.204776 i & 13.6381\, -1.07519 i
   & 0.687784\, -0.78085 i \\
 2.46361\, -0.150882 i & -4.19001-0.416848 i & 3.20716\, -0.601795 i & 0.687784\,
   -0.78085 i & 8.89094\, -0.20822 i \\
\end{pmatrix},
}
\end{align}
for $\q=5, N_A=N_B=N_C=N_D=N_E=1$. The numerical values of the multi-entropy calculated from $W$ \eqref{Wq5} are shown in Table \ref{table:GMq5}, which satisfy the collapse relation \eqref{eq:collapseGaussianq5} at $n=2,3,4$, but the collapse relation does not hold true at $n=5$.

\begin{table}[h]
\centering
\begin{tabular}{|c|c|c|c|c|} \hline
  & $n=2$ & $n=3$ & $n=4$ & $n=5$ \\ \hline
   $S_n^{(5)}[1:1:1:1:1]$ & $0.964590389$ &$0.748722339$ & $0.667162720$ & $0.625615214$ \\ \hline
$S_n^{(4)}[2:1:1:1]$ & $8.717569328$ &$6.844868393$ & $6.109423997$ & $5.730494855$ \\ \hline
$S_n^{(3)}[2:2:1]$ & $11.575084670$ &$9.240804277$ & $8.273640496$ & $7.765273335$ \\ \hline
$S_n^{(3)}[3:1:1]$ & $6.860900202$ &$5.488826019$ & $4.915168460$ & $4.613164247$ \\ \hline
$S_n^{(2)}[3:2]$ & $5.715030683$ &$4.706331154$ & $4.245740053$ & $3.992366318$ \\ \hline
$S_n^{(2)}[4:1]$ & $2.001692430$ &$1.642399044$ & $1.478676615$ & $1.389482975$ \\ \hline
$\GM_n^{(5)}(0)$ & $0.000000000$ &$0.000710412$ & $0.000642191$ & $0.000558730$ \\ 
\hline
$\frac{n-1}{2n^2}\partial_b\GM_n^{(5)}$ & $0.000000000$ &$0.000710412$ & $0.000642191$ & $0.000527012$ \\ \hline
 \end{tabular}
 \caption{Numerical values of the multi-entropy computed from $W$ \eqref{Wq5}, which satisfy the collapse relation \eqref{eq:collapseGaussianq5} at $n=2,3,4$, but the collapse relation does not hold true at $n=5$.}
\label{table:GMq5}
 \end{table}


\section{Error Propagation and Numerical Sensitivity of the $\mathtt{q}=4$, $n=2$ Genuine Multi-Entropy} 
\label{app:NumPerturb}

In this appendix we discuss the propagation of numerical integration errors from the replica partition functions into the genuine Rényi multi-entropy. The analysis explains why a direct numerical verification of the perturbative expansion of $\GM_{2}^{(4)}(a=1/12;\lambda)$ is substantially more demanding than the numerical evaluation of the individual replica partition functions. For $\mathtt{q}=4$, $n=2$ and $a=1/12$, the genuine multi-entropy is given by 
\begin{equation} 
\label{eq:GM4_n2_definition} 
\GM_{2}^{(4)}\left(a=\frac1{12}\right) = S_{2}^{(4)}[1:1:1:1] -\frac13 S_{2}^{(3)}[2:1:1] +\frac14 S_{2}^{(2)}[3:1] +\frac1{12}S_{2}^{(2)}[2:2]. 
\end{equation} 
Using the definitions of the Rényi multi-entropies in terms of replica partition functions, one may rewrite this quantity directly as 
\begin{equation} 
\label{eq:GM4_n2_logs} 
\begin{split} 
\GM_{2}^{(4)}\left(a=\frac1{12}\right)= &-\frac14\log Z_{2}^{(4)}(A:B:C:D)+\frac16 \sum_{\Pi_{211}} \log Z_{2}^{(3)}(\Pi_{211}) \\ &  -\frac1{12}\sum_{\Pi_{22}} \log Z_{2}^{(2)}(\Pi_{22}) -\frac14\sum_{\Pi_{31}} \log Z_{2}^{(2)}(\Pi_{31}), \end{split} 
\end{equation} 
where the sums are taken over all partitions belonging to the corresponding Young-diagram classes. Exploiting the permutation symmetries of the model, there are only six independent replica partition functions, $\Bigl\{ Z_{2}^{(4)}(A:B:C:D), Z_{2}^{(3)}(AB:C:D), Z_{2}^{(3)}(AD:B:C), Z_{2}^{(2)}(AB:CD), Z_{2}^{(2)}(ABC:D), Z_{2}^{(2)}(ABD:C) \Bigr\}$ and Eq.~\eqref{eq:GM4_n2_logs} becomes 
\begin{equation} 
\label{eq:GM4_n2_logs_reduced} 
\begin{split} 
\GM_{2}^{(4)}\left(a=\frac1{12}\right) = & -\frac14\log Z_{2}^{(4)}(A:B:C:D) +\frac12\log Z_{2}^{(3)}(AB:C:D) \\ & +\frac12\log Z_{2}^{(3)}(AD:B:C) -\frac14\log Z_{2}^{(2)}(AB:CD) \\ & -\frac14\log Z_{2}^{(2)}(ABC:D) -\frac34\log Z_{2}^{(2)}(ABD:C). 
\end{split} 
\end{equation} 
Suppose that each replica partition function is evaluated numerically with a relative error, 
\begin{equation} 
\label{eq:relative_error_definition} 
Z_r^{\rm num} = Z_r(1+\varepsilon_r), 
\end{equation} 
where the index $r$ labels the corresponding replica partition function. Expanding the logarithm yields
\begin{equation} 
\label{eq:log_expansion_error} 
\log Z_r^{\rm num} = \log Z_r + \varepsilon_r - \frac12\varepsilon_r^2 + O(\varepsilon_r^3). 
\end{equation} 
Keeping only the leading contribution, the resulting uncertainty in the genuine multi-entropy is 
\begin{equation} 
\label{eq:delta_GM_exact} 
\begin{split} 
\delta \GM_{2}^{(4)} = & -\frac14\varepsilon_4 +\frac12\varepsilon_{211}^{(A)} +\frac12\varepsilon_{211}^{(B)} -\frac14\varepsilon_{22} -\frac14\varepsilon_{31}^{(A)} -\frac34\varepsilon_{31}^{(B)} +O(\varepsilon^2), 
\end{split} 
\end{equation} 
where the notation has been abbreviated according to
\begin{equation} 
\label{eq:error_labels} 
\begin{aligned} 
\varepsilon_4 &= \frac{\delta Z_{2}^{(4)}(A:B:C:D)} {Z_{2}^{(4)}(A:B:C:D)},\,\,\varepsilon_{211}^{(A)} = \frac{\delta Z_{2}^{(3)}(AB:C:D)} {Z_{2}^{(3)}(AB:C:D)},\,\,\varepsilon_{211}^{(B)} = \frac{\delta Z_{2}^{(3)}(AD:B:C)} {Z_{2}^{(3)}(AD:B:C)},  \\ 
\varepsilon_{22} &= \frac{\delta Z_{2}^{(2)}(AB:CD)} {Z_{2}^{(2)}(AB:CD)},\,\, 
\varepsilon_{31}^{(A)} = \frac{\delta Z_{2}^{(2)}(ABC:D)} {Z_{2}^{(2)}(ABC:D)}, \,\,\varepsilon_{31}^{(B)} = \frac{\delta Z_{2}^{(2)}(ABD:C)} {Z_{2}^{(2)}(ABD:C)}. 
\end{aligned} 
\end{equation} 
Assuming statistically independent numerical uncertainties, standard error propagation yields 
\begin{equation} 
\label{eq:variance_GM} 
\begin{split} 
\sigma_{\GM}^{2} = & \frac1{16}\sigma_4^{2} +\frac14\sigma_{211,A}^{2} +\frac14\sigma_{211,B}^{2} +\frac1{16}\sigma_{22}^{2} +\frac1{16}\sigma_{31,A}^{2} +\frac9{16}\sigma_{31,B}^{2}. 
\end{split} 
\end{equation} 
If all replica partition functions are known with approximately the same relative precision, $ \sigma_r\simeq \sigma_Z, $ then Eq.~\eqref{eq:variance_GM} reduces to
\begin{equation} 
\label{eq:uniform_error_estimate} 
\sigma_{\GM} = \sqrt{\frac{20}{16}}\, \sigma_Z \simeq 1.118\,\sigma_Z. 
\end{equation} 
Therefore the numerical uncertainty in the genuine multi-entropy is of the same order as the relative uncertainty of the replica partition functions themselves. The crucial difficulty is that the perturbative signal is extremely small. For the quartically perturbed Gaussian model ~\eqref{eq:PerturbedGaussianq4}, we obtained~\eqref{eq:GMq4n2LambdaSq}
\begin{equation} 
\label{eq:GM_exact_series} 
\GM_{2}^{(4)} \left(a=\frac1{12};\lambda\right) = \frac{113}{153600}\lambda - \frac{5039363}{737280000}\lambda^{2} + O(\lambda^{3}). 
\end{equation} 
The numerical values of the first two coefficients are
\begin{equation} 
\label{eq:coefficients_numeric} 
A = \frac{113}{153600} = 7.35677\times 10^{-4}, \qquad B = \frac{5039363}{737280000} =  6.83507 \times 10^{-3}. \end{equation} 
Over the interval $ 0\le \lambda \le 1/500, $ the linear contribution is at most $A\lambda \lesssim 1.47\times 10^{-6}$, while the quadratic correction contributes only $B\lambda^{2} \lesssim 2.73\times 10^{-8}$. Consequently, in order to resolve the linear signal with roughly ten percent accuracy, one requires $\sigma_{\GM} \lesssim 10^{-7}$, which implies $\sigma_Z \lesssim 10^{-7}$. To distinguish the quadratic correction from the linear behavior, the uncertainty must be significantly smaller than $\sigma_{\GM} \lesssim 10^{-9}$, which translates into $\sigma_Z \lesssim 10^{-9}$.

The dominant source of error is the evaluation of $Z_{2}^{(4)}(A:B:C:D)$, which is represented by an eight-dimensional integral after integrating out the remaining replica degrees of freedom. In contrast, the quantities $Z_{2}^{(2)}(AB:CD)$, $Z_{2}^{(2)}(ABC:D)$, $Z_{2}^{(2)}(ABD:C)$ and the corresponding $\mathtt{q}=3$ partition functions reduce to two- and four-dimensional integrals and can typically be computed with substantially higher precision. Since $Z_{2}^{(4)}(A:B:C:D)$ enters Eq.~\eqref{eq:GM4_n2_logs_reduced} with a non-negligible coefficient, the uncertainty of this eight-dimensional integral ultimately controls the precision achievable for the genuine multi-entropy. Therefore, although deviations of order $10^{-3}$ in the individual replica partition functions may appear numerically small, they are several orders of magnitude larger than the perturbative signal encoded in Eq.~\eqref{eq:GM_exact_series}. The resulting cancellation problem renders a direct numerical verification of the quadratic correction impractical without substantially improving the precision of the numerical evaluation of the underlying replica partition functions.


\bibliographystyle{apsrev4-2}
\bibliography{refs}
\end{document}